\documentclass[11pt]{article}
\usepackage{natbib}
\usepackage{amsmath,amssymb,amsfonts,amsthm,mathtools,latexsym}
\usepackage[all]{xy}
\usepackage{float}
\usepackage{graphicx,epstopdf}
\usepackage{url}
\usepackage{appendix}
\usepackage{enumerate}
\usepackage{multirow}
\usepackage{xcolor}
\usepackage[left=2cm,top=2cm,right=2cm,bottom=2cm]{geometry}
\usepackage{booktabs}
\usepackage[colorlinks=true,
            linkcolor=blue,
            citecolor=blue,
            urlcolor=blue]{hyperref}
\usepackage{caption}
\usepackage{tabularx}
\usepackage{booktabs}
\usepackage{array}

\newcolumntype{C}[1]{>{\centering\arraybackslash}p{#1}}
\newcolumntype{L}{>{\raggedright\arraybackslash}X}

\usepackage{microtype}
\numberwithin{equation}{section}

\begin{document}

\title{\huge Quantifying the opportunities and limitations \\of reactive vaccination against measles using a \\Bayesian--stochastic framework}

\author{%
Mahmudul Bari Hridoy$^{1,2}$ \and
S M Mustaquim$^{3}$\and
Asir Intesar Tushar$^{4}$
}

\date{}
\maketitle 
\vspace{-0.8cm}

% Centered footnote rule
\setlength{\skip\footins}{15pt}

\renewcommand{\footnoterule}{%
  \kern -3pt
  \hbox to \linewidth{\hfil\rule{0.45\linewidth}{0.4pt}\hfil}
  \kern 10pt
}

% Unmarked, centered affiliation footnote
\begingroup
\renewcommand{\thefootnote}{}
\footnotetext[0]{%
\centering
$^{1}$Department of Mathematics, Virginia Tech, Blacksburg, VA 24061, USA\\
$^{2}$Virginia Tech Center for the Mathematics of Biosystems, Virginia Tech, Blacksburg, VA 24061, USA\\
$^{3}$Department of Mathematical Sciences, The University of Texas at El Paso, El Paso, TX 79968, USA\\
$^{4}$Department of Mathematics, The University of Tennessee, Knoxville, Knoxville, TN 37996, USA\\
Correspondence: \texttt{barihridoy@vt.edu}\par
}
\endgroup

\vspace{0.20cm}
%%%%%%%%%%%%%%%%%%%%%%%%%%%%%%%%
\begin{abstract}
Reactive vaccination provides an opportunity to control infectious disease outbreaks, but its effectiveness is often limited by response delays and available vaccination resources. An important question is whether increasing vaccination reach can compensate for delayed intervention and, if so, to what extent. Here, we develop a Bayesian--stochastic framework to quantify the opportunities and limitations of reactive vaccination. The framework combines a deterministic compartmental model incorporating seasonal transmission and two-dose vaccination with a branching process approximation to efficiently compute finite-time outbreak probabilities. Using the 2025 Texas measles outbreak as a case study, we employ Bayesian inference to estimate key epidemiological parameters and quantify uncertainty in the effectiveness of vaccination strategies. We show that the window of opportunity for outbreak prevention can be considerably shorter than that for disease burden reduction. For a prescribed reduction in outbreak probability, we characterize the critical vaccination reach and derive a theoretical upper bound on the response delay beyond which the target cannot be achieved regardless of vaccination reach. Our results further show that the benefits of increasing vaccine availability depend on dose allocation, response timing, and vaccine delivery rates. Repeated vaccination campaigns can substantially reduce disease burden without necessarily achieving sustained reductions in outbreak risk. These findings highlight the importance of distinguishing outbreak prevention from mitigation when designing reactive vaccination strategies. More generally, our framework provides a computationally efficient means of assessing the feasibility of outbreak prevention targets under epidemiological uncertainty and identifying the fundamental limitations imposed by delayed intervention.
\end{abstract}
%%%%%%%%%%%%%%%%%%%%%%%%%%%%%%%%


\vspace{-0.25cm}

%%%%%%%%%%%%%%%%%%%%%%%%%%%%%%%%
\section*{Author summary}
%%%%%%%%%%%%%%%%%%%%%%%%%%%%%%%%

{\small The recent loss of measles elimination status in the United States has renewed the need for effective outbreak response alongside routine vaccination. However, response delays and limited vaccine availability can compromise vaccination efforts. Can vaccinating more individuals compensate for a delayed response? We develop a computational modeling framework to investigate this question using the 2025 Texas measles outbreak. We find that with increasing response delay, the benefits of vaccination for preventing a large outbreak can decline faster than those for reducing the total number of cases. The time available for prevention depends on the outbreak size of concern and the number of individuals already infected. Our approach estimates the proportion of susceptible individuals who need vaccination to achieve a specified reduction in outbreak risk and identifies a delay beyond which vaccinating more individuals cannot achieve this target. We further show that the benefits of increasing vaccine availability depend on how doses are allocated, how early vaccination begins, and how rapidly vaccines are administered. Our findings can inform reactive vaccination strategies as part of broader efforts to control measles outbreaks and regain elimination status, while our framework can be adapted to study reactive vaccination against other infectious diseases.}

%%%%%%%%%%%%%%%%%%%%%%%%%%%%%%%%
\section{Introduction} \label{sec:intro}
%%%%%%%%%%%%%%%%%%%%%%%%%%%%%%%%

Measles is a highly contagious respiratory disease caused by the measles virus (species \textit{Morbillivirus hominis}) \cite{ictv_paramyxoviridae}. The virus is transmitted primarily through airborne particles and humans are its only natural hosts \cite{cdc_measles}. Measles typically begins with fever, cough, runny nose, and red eyes, followed by a characteristic rash \cite{do2025measles}. The disease can cause severe complications such as pneumonia and encephalitis and may lead to death. Infection can also weaken the immune system, increasing susceptibility to other infections \cite{who_measles}.

Since the introduction of the measles vaccine in 1963, vaccination has been the primary means of measles prevention and control. However, disruptions to routine immunization programs during the coronavirus disease 2019 (COVID-19) pandemic and growing vaccine hesitancy have contributed to declining vaccination coverage and the global resurgence of measles~\cite{do2025measles,who2026progress}. In the United States, the number of confirmed measles cases increased more than thirtyfold between 2024 and 2026~\cite{cdc_measles_cases}, with substantial outbreaks occurring in communities with low vaccination coverage~\cite{who2026progress,dong2025trends}. Among these, the 2025 outbreak centered in West Texas resulted in more than 750 confirmed cases~\cite{texas2025outbreak}. Although measles was declared eliminated in the United States in 2000, sustained transmission led to the loss of its elimination status in November 2026~\cite{who2026progress}. Regaining measles elimination requires not only maintaining high population immunity but also determining how and when to deploy available vaccination resources in response to emerging outbreaks.

Routine vaccination against measles consists of two doses of the combined measles--mumps--rubella (MMR) vaccine, with one and two doses being approximately 93\% and 97\% effective against measles, respectively~\cite{cdc_mmr}. While maintaining high routine vaccination coverage remains essential for disease prevention, reactive vaccination provides an additional opportunity to limit transmission following the introduction of infection~\cite{lessler2016impact,gastanaduy2018public}. For diseases such as measles, where outbreaks can occur sporadically, uncertainty in the timing and magnitude of outbreaks poses challenges for the rapid implementation of such vaccination campaigns. Additional challenges include delays in outbreak detection and response, limited vaccine availability, and constraints on delivery capacity \cite{tao2018logistical,msf_outbreak_vaccination,bonacic2012effectiveness}. These challenges motivate an assessment of what can be achieved through reactive vaccination under different transmission conditions and constraints on response timing and vaccination coverage.

Mathematical models have long been used to study the transmission dynamics of infectious diseases and evaluate the effectiveness of control interventions~\cite{anderson1982directly,hethcote2000mathematics}. For measles, these models have been used to investigate the effects of vaccination coverage, vaccine efficacy, and population heterogeneity on disease transmission and elimination~\cite{glasser2016effect,hao2019evaluating}. Recent modeling studies have examined the consequences of declining vaccination coverage in the United States~\cite{kiang2025modeling,oveson2026projected} and the role of vaccination in controlling the 2025 Texas measles outbreak~\cite{chukwu2026forecasting,oraby2026measles}.

Seasonal variation in measles transmission has been associated with changes in contact patterns during school terms and holidays~\cite{earn2000simple,dalziel2016persistent}, while environmental conditions such as humidity may also influence transmission through their effects on airborne viral survival~\cite{wellham2026systematic}. Such temporal variation plays an important role in shaping measles epidemic dynamics and influencing the effectiveness of vaccination campaigns~\cite{ibrahim2023stability,thakkar2019decreasing}. Alongside temporal variation in transmission, stochasticity plays an important role in determining whether an introduction of infection leads to an outbreak or dies out. Branching process models have been widely employed to characterize epidemic risks and disease extinction in temporally varying environments~\cite{farrington2003branching,bacaer2014probability,kaye2022direct}. However, eventual extinction-based measures may underestimate the risk of substantial outbreaks when transmission conditions vary over time. Threshold-based measures of epidemic risk have therefore been proposed as an alternative for quantifying outbreak probabilities~\cite{kaye2025quantifying}.

Previous modeling studies of reactive vaccination have examined the effects of response timing, vaccination coverage, and logistical constraints on outbreak probability and size~\cite{tao2018logistical,bonacic2012effectiveness,grais2008time}. While these studies provide important insights into the effectiveness of reactive vaccination, an important question is whether a prescribed reduction in outbreak probability is achievable given available vaccination resources and the time required to initiate a response. In particular, to what extent can increasing vaccination reach compensate for delays in intervention, and is there a point beyond which the desired reduction becomes unattainable? Addressing these questions requires distinguishing between outbreak prevention and mitigation, since vaccination may still reduce disease burden even when the opportunity to prevent a substantial outbreak has largely diminished.

In this study, we develop a Bayesian--stochastic framework to quantify the opportunities and limitations of reactive vaccination (Fig.~\ref{fig:framework}). We combine a deterministic compartmental model incorporating seasonal transmission and two-dose vaccination with a branching process approximation (BPA) to efficiently compute the probability of reaching a specified outbreak threshold within a finite time horizon without relying on repeated stochastic simulations. We assess the accuracy of the BPA by comparing its estimates with those obtained from continuous-time Markov chain (CTMC) simulations under different vaccination scenarios. Using the 2025 Texas measles outbreak as a case study, we employ Bayesian inference to estimate epidemiological parameters and quantify uncertainty in intervention outcomes. We characterize the critical vaccination reach required to achieve a prescribed reduction in outbreak probability and establish a theoretical upper bound on the response delay beyond which the target cannot be achieved, regardless of vaccination reach. We further examine how the opportunities for outbreak prevention and mitigation depend on epidemiological conditions, logistical constraints, and repeated vaccination campaigns.

The remainder of the paper is organized as follows. Section~\ref{sec:model} presents the mathematical model and branching process approximation. Section~\ref{sec:calibration} describes the Bayesian parameter estimation and model calibration. Section~\ref{sec:results} presents the numerical results, followed by a discussion of the main findings, limitations, and implications in Section~\ref{sec:discussion}.

%%%%%%%%%%%%%%%%%%%%%%%%%%%%%%%%
\section{Model Formulation} \label{sec:model}
%%%%%%%%%%%%%%%%%%%%%%%%%%%%%%%%

\subsection{Deterministic model}
\label{sec:deterministic}

\begin{figure}[H]
\centering
\includegraphics[width=.75\textwidth]{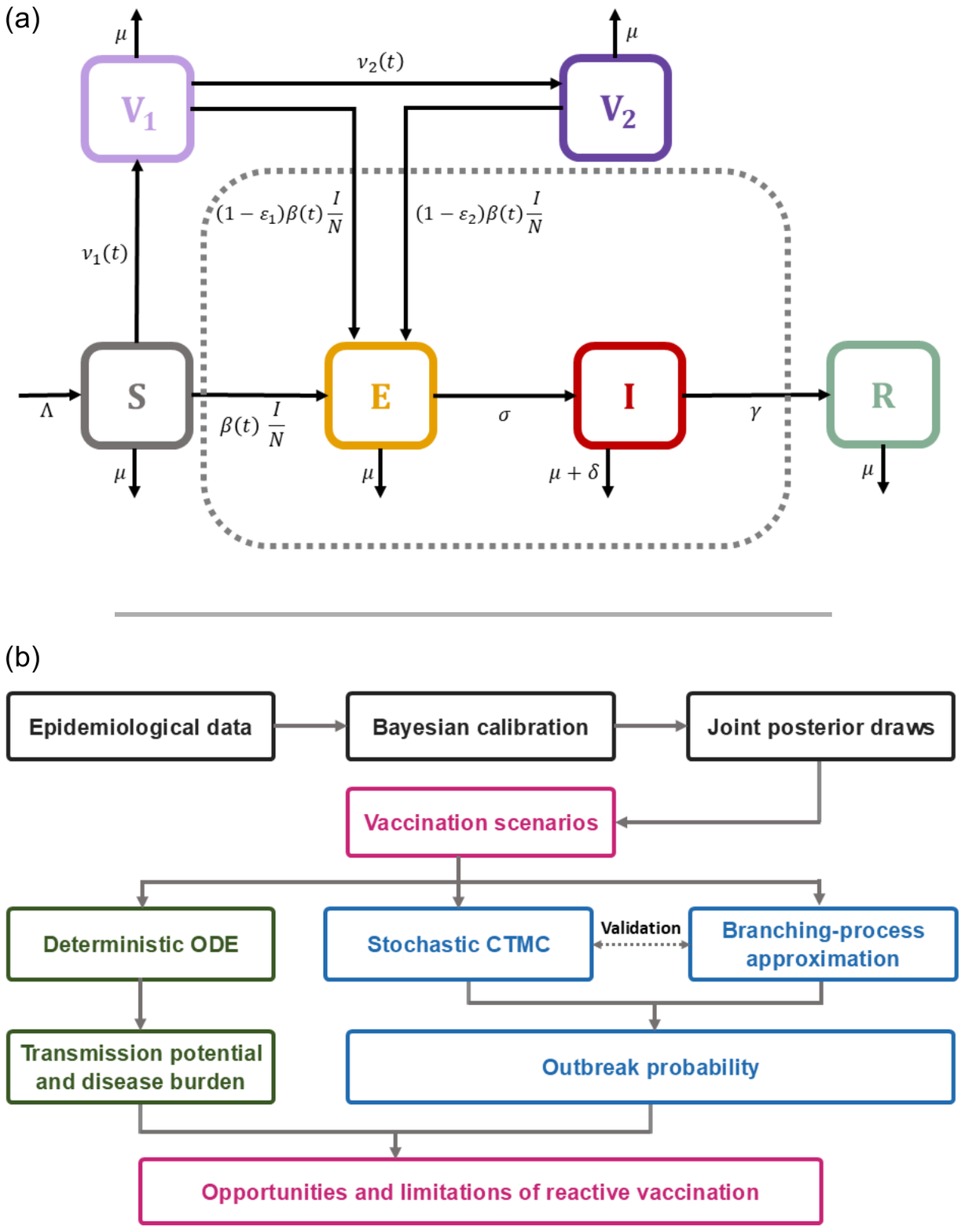}
\caption{\textbf{Compartmental model and computational framework for evaluating reactive vaccination strategies.} (a) Compartmental diagram of the model. The dotted curve encloses the infected compartments $E$ and $I$ used in the branching-process approximation (Section~\ref{sec:bpa}). (b) Schematic representation of the computational framework.}
\label{fig:framework}
\end{figure}

We develop a compartmental model of measles transmission with two-dose vaccination. The population is divided into six compartments: susceptible ($S$), one-dose vaccinated ($V_1$), two-dose vaccinated ($V_2$), exposed ($E$), infectious ($I$), and recovered ($R$). Susceptible individuals are recruited at rate $\Lambda$ and receive their first vaccine dose at rate $\nu_1(t)$. Eligible individuals in $V_1$ receive their second dose at rate $\nu_2(t)$, with $V_{1,e}(t)\leq V_1(t)$ denoting the eligible population. Vaccine protection is modeled as a reduction in susceptibility to infection. The force of infection on $V_1$ and $V_2$ is multiplied by $1-\varepsilon_1$ and $1-\varepsilon_2$, respectively, where $\varepsilon_1$ and $\varepsilon_2$ denote vaccine efficacies against infection. Thus, breakthrough infections may occur in both vaccinated classes, but at lower rates than among unvaccinated individuals. All newly infected individuals enter the exposed class $E$, regardless of vaccination status, and progress to the infectious class $I$ at rate $\sigma$. Infectious individuals recover at rate $\gamma$ and may also experience disease-induced mortality at rate $\delta$. Natural mortality occurs in all compartments at rate $\mu$. We assume that vaccine-induced and infection-induced immunity do not wane over the time horizon considered. Under these assumptions, the dynamics of measles transmission are governed by the following system, where dot notation represents the time derivative

\begin{equation}
\begin{aligned}
\dot S &= \Lambda-\beta(t)\frac{SI}{N}-\bigl(\nu_1(t)+\mu\bigr)S,\\[1mm]
\dot V_1 &= \nu_1(t)S-\nu_2(t)V_{1,e}-(1-\varepsilon_1)\beta(t)\frac{V_1I}{N}-\mu V_1,\\[1mm]
\dot V_2 &= \nu_2(t)V_{1,e}-(1-\varepsilon_2)\beta(t)\frac{V_2I}{N}-\mu V_2,\\[1mm]
\dot E &= \beta(t)\frac{I}{N}\bigl[S+(1-\varepsilon_1)V_1+(1-\varepsilon_2)V_2\bigr]-(\sigma+\mu)E,\\[1mm]
\dot I &= \sigma E-(\gamma+\mu+\delta)I,\\[1mm]
\dot R &= \gamma I-\mu R,
\end{aligned}
\label{eq:measles_model}
\end{equation}
where $N=S+V_1+V_2+E+I+R$ is the total population. The model structure is shown in Fig.~\ref{fig:framework}, and the state variables and parameters are listed in Table~\ref{tab:model_parameters}.

\begin{table}[H]
\centering
\caption{State variables and parameters of model~\eqref{eq:measles_model}. Parameter values and their sources are given in Section~\ref{sec:calibration}.}
\label{tab:model_parameters}
\footnotesize
\renewcommand{\arraystretch}{1}
\setlength{\tabcolsep}{6pt}
\begin{tabular}{c l c}
\toprule
\textbf{Symbol} & \textbf{Description} & \textbf{Units}\\
\midrule
$S$ & Unvaccinated susceptible individuals & persons\\
$V_1$ & One-dose vaccinated individuals & persons\\
$V_{1,e}$ & One-dose vaccinated individuals eligible for a second dose & persons\\
$V_2$ & Two-dose vaccinated individuals & persons\\
$E$ & Exposed individuals & persons\\
$I$ & Infectious individuals & persons\\
$R$ & Recovered individuals & persons\\
\midrule
$\Lambda$ & Recruitment rate & persons day$^{-1}$\\
$\mu$ & Natural mortality rate & day$^{-1}$\\
\midrule
$\beta(t)$ & Transmission rate, Eq.~\eqref{eq:seasonal_beta} & day$^{-1}$\\
$\nu_1(t)$ & First-dose vaccination rate & day$^{-1}$\\
$\nu_2(t)$ & Second-dose vaccination rate among eligible individuals & day$^{-1}$\\
\midrule
$\sigma$ & Progression rate from exposed to infectious & day$^{-1}$\\
$\gamma$ & Recovery rate & day$^{-1}$\\
$\delta$ & Disease-induced mortality rate & day$^{-1}$\\
\midrule
$\varepsilon_1$ & Reduction in susceptibility after one dose & --\\
$\varepsilon_2$ & Reduction in susceptibility after two doses & --\\
\bottomrule
\end{tabular}
\end{table}

%%%%%%%%%%%%%%%%%%%%%%%%%%%%%%%%
\subsection{Time-dependent parameters}
\label{sec:timedep}
%%%%%%%%%%%%%%%%%%%%%%%%%%%%%%%%

\begin{enumerate}[(i)]

\item \label{item:beta_seasonal} Transmission rate:

In branching-process analyses of outbreak risk in periodically varying environments, the transmission rate $\beta$ is often modeled as a continuous, $\omega$-periodic function. This allows asymptotic outbreak and extinction probabilities to be characterized over a single period \cite{hridoy2025investigating,allen2021stochastic,hridoy2025exploration}. However, outbreaks of diseases such as measles do not necessarily follow a regular seasonal pattern. Outbreaks may occur within a relatively short portion of the year, followed by prolonged periods with little or no reported incidence. Extending a sinusoidal function fitted to such outbreak data over the entire period may introduce transmission peaks that are not supported by the observations (Fig.~\ref{fig:calibration}).

To retain the mathematical advantages of periodicity without imposing a sinusoidal pattern throughout the period, we consider a piecewise transmission function. We use a sinusoidal component over the estimation window $[0,T_c]$, followed by an exponential decay toward a background transmission level and a gradual return to its initial value. Over one period,

\begin{equation}
\beta(t)=
\begin{cases}
\bar\beta\left[1+a\cos\left(\dfrac{2\pi(t-t_p)}{\omega}\right)\right],
& 0\leq t\leq T_c,\\[10pt]
\bigl[1-\psi(t)\bigr]\bigl\{\beta_b+
[\beta(T_c)-\beta_b]e^{-\kappa(t-T_c)}\bigr\}
+\psi(t)\,\beta(0),
& T_c<t<\omega,
\end{cases}
\label{eq:seasonal_beta}
\end{equation}

\noindent extended periodically by $\beta(t+\omega)=\beta(t)$. Here, $\omega$ is the period, $\bar\beta>0$ is the mean of the sinusoidal component, $0\leq a<1$ is its relative amplitude, $t_p\in[0,\omega)$ is its peak phase, and $\kappa>0$ is the transmission decay rate. The background transmission rate is defined as $\beta_b=\bar\beta(1-a)$, corresponding to the minimum of the sinusoidal component. Thus, uncertainty in the estimated transmission parameters is carried forward to the background transmission rate.

The transition function
\[
\psi(t)=
\begin{cases}
0, & 0\leq t\leq \omega-\ell,\\[2pt]
\tfrac12\bigl[1-\cos\bigl(\pi(t-\omega+\ell)/\ell\bigr)\bigr],
& \omega-\ell<t<\omega,
\end{cases}
\]
with return interval $0<\ell\leq\omega-T_c$, ensures continuity between consecutive periods.

This formulation allows transmission during and outside the outbreak period to be described separately while preserving periodicity. The post-outbreak transmission profile can be informed by additional incidence data when available.

\item \label{item:vaccination} Vaccination rates:

Vaccination occurs through limited reactive campaigns with first- and second-dose rates $\nu_1(t)$ and $\nu_2(t)$. A campaign starts $\tau$ days after the beginning of a period and lasts $d_v$ days, with $\tau+d_v\leq\omega$:
\begin{equation}
\nu_r(t)=\nu_r^{\mathrm{camp}}\sum_{k\in\mathcal K}\mathbf 1_{[k\omega+\tau,\,k\omega+\tau+d_v)}(t),\qquad r=1,2,
\label{eq:campaign}
\end{equation}
where $\mathcal K=\{0\}$ for a single campaign and $\mathcal K=\{0,1,\dots,n-1\}$ for campaigns repeated in each of $n$ periods. The campaign rates are determined by the nominal vaccination reaches $f_S,f_V\in[0,1)$:
\begin{equation}
\nu_1^{\mathrm{camp}}=-\frac{\ln(1-f_S)}{d_v},\qquad
\nu_2^{\mathrm{camp}}=-\frac{\ln(1-f_V)}{d_v},
\label{eq:reach}
\end{equation}
where $f_S$ and $f_V$ denote the fractions of the susceptible and eligible one-dose vaccinated populations at the start of a campaign that receive vaccination by its end in the absence of infection and demographic turnover.

To distinguish individuals eligible for a second dose from those receiving their first dose during the same campaign, let $V_{1,e}$ denote the eligible subset of $V_1$. At the beginning of each campaign, $t_k=k\omega+\tau$, we assume $V_{1,e}(t_k)=V_1(t_k)$. During the campaign, the eligible population satisfies
\begin{equation}
\frac{dV_{1,e}}{dt}=-\left[\nu_2(t)+(1-\epsilon_1)\beta(t)\frac{I}{N}+\mu\right]V_{1,e},\qquad t_k\leq t<t_k+d_v.
\label{eq:eligible}
\end{equation}
Thus, individuals receiving their first dose during a campaign are not eligible for a second dose within the same campaign.

\end{enumerate}
%%%%%%%%%%%%%%%%%%%%%%%%%%%%%%%%%%%%%%%%%%%%%%%%%%%%
\subsection{Stochastic model}\label{sec:ctmc}
%%%%%%%%%%%%%%%%%%%%%%%%%%%%%%%%%%%%%%%%%%%%%%%%%%%%

To account for demographic and transmission stochasticity, we formulate a continuous-time Markov chain (CTMC) analogue of model~\eqref{eq:measles_model}, following \cite{hridoy2025investigating,hridoy2024data}. The state of the process at time $t$ is
\begin{equation}
X(t)=\bigl(S(t),V_1(t),V_2(t),E(t),I(t),R(t),V_{1,e}(t)\bigr)\in\mathbb Z_{\ge0}^{7},
\end{equation}
where $V_{1,e}(t)\leq V_1(t)$ and $N(t)$ denotes the sum of the first six components. At the beginning of each campaign, we set $V_{1,e}(t_k)=V_1(t_k)$, and outside campaigns we set $V_{1,e}(t)=0$. For simplicity, we use the same notation for the state variables and parameters as in the deterministic model, although the state variables are now discrete random variables and the flows in Eq.~\eqref{eq:measles_model} determine the rates of discrete events. Because $\beta(t)$ and $\nu_r(t)$ depend on time, so do the transition rates, and $\{X(t):t\geq0\}$ is a time-nonhomogeneous CTMC. For a sufficiently small time interval $\Delta t$ not containing a scheduled reset, the probability of each event is approximately its transition rate multiplied by $\Delta t$. Specifically, for event $j$ with state change $\mathbf v_j$ and rate $q_j(X,t)$ (Table~\ref{tab:ctmc_transitions}),
\begin{equation}
\mathbb P\bigl\{X(t+\Delta t)-X(t)=\mathbf v_j \,\big|\, X(t)\bigr\}=q_j\bigl(X(t),t\bigr)\Delta t+o(\Delta t),
\label{eq:ctmc_transition}
\end{equation}
and the probability of no event in $(t,t+\Delta t]$ is $1-\sum_j q_j(X(t),t)\Delta t+o(\Delta t)$.

\begin{table}[H]
\centering
\caption{Transitions of the CTMC. State changes refer to $(S,V_1,V_2,E,I,R,V_{1,e})$, and $\mathbf e_Z$ denotes the unit vector for compartment $Z$.}
\label{tab:ctmc_transitions}
\renewcommand{\arraystretch}{1.25}
\small
\begin{tabular}{c l c c}
\toprule
\textbf{Event} & \textbf{Description} & \textbf{State change $\mathbf v_j$} & \textbf{Rate $q_j(X,t)$}\\
\midrule
1 & Recruitment & $(1,0,0,0,0,0,0)$ & $\Lambda$\\
2 & Infection of a susceptible individual & $(-1,0,0,1,0,0,0)$ & $\displaystyle\beta(t)SI/{N}$\\
3a & Breakthrough infection (eligible $V_1$) & $(0,-1,0,1,0,0,-1)$ & $\displaystyle(1-\varepsilon_1)\beta(t)V_{1,e}I/{N}$\\
3b & Breakthrough infection (ineligible $V_1$) & $(0,-1,0,1,0,0,0)$ & $\displaystyle(1-\varepsilon_1)\beta(t)(V_1-V_{1,e})I/{N}$\\
4 & Breakthrough infection after two doses & $(0,0,-1,1,0,0,0)$ & $\displaystyle(1-\varepsilon_2)\beta(t)V_2I/{N}$\\
5 & First vaccine dose & $(-1,1,0,0,0,0,0)$ & $\nu_1(t)S$\\
6 & Second vaccine dose & $(0,-1,1,0,0,0,-1)$ & $\nu_2(t)V_{1,e}$\\
7 & Progression to infectiousness & $(0,0,0,-1,1,0,0)$ & $\sigma E$\\
8 & Recovery & $(0,0,0,0,-1,1,0)$ & $\gamma I$\\
9 & Disease-induced death & $(0,0,0,0,-1,0,0)$ & $\delta I$\\
10a & Natural death, $Z\in\{S,V_2,E,I,R\}$ & $-\mathbf e_Z$ & $\mu Z$\\
10b & Natural death (eligible $V_1$) & $(0,-1,0,0,0,0,-1)$ & $\mu V_{1,e}$\\
10c & Natural death (ineligible $V_1$) & $(0,-1,0,0,0,0,0)$ & $\mu(V_1-V_{1,e})$\\
\bottomrule
\end{tabular}
\end{table}

%%%%%%%%%%%%%%%%%%%%%%%%%%%%%%%%%%%%%%%%%%%%%%%%%%%%
\subsection{Branching-process approximation}\label{sec:bpa}
%%%%%%%%%%%%%%%%%%%%%%%%%%%%%%%%%%%%%%%%%%%%%%%%%%%%

When infection is rare, such as during the early stages of an outbreak, the stochastic dynamics of the system can be approximated by a branching process involving the exposed and infectious compartments~\cite{hridoy2025investigating,hridoy2026stochastic,hridoy2025infectious}. We apply a branching-process approximation (BPA) to study the probability of an outbreak following the introduction of a small number of exposed or infectious individuals into a population. Given the slow demographic turnover relative to the time scale of infection, we neglect recruitment and mortality in the uninfected population, so that its composition changes only through vaccination. For a prescribed vaccination strategy $u$, we denote the corresponding disease-free trajectory by
\[
\mathbf X_u(t)=\bigl(S_u(t),V_{1,u}(t),V_{2,u}(t),0,0,R_u\bigr),
\]
which evolves only through vaccination, subject to the second-dose eligibility condition, with $R_u$ constant. The rate at which one infectious individual produces new exposed individuals along this trajectory is
\begin{equation}
\lambda_u(t)=\beta(t)\,q_u(t),\qquad q_u(t)=\frac{S_u(t)+(1-\varepsilon_1)V_{1,u}(t)+(1-\varepsilon_2)V_{2,u}(t)}{N_0},
\label{eq:BPA_infection_rate}
\end{equation}
where $q_u(t)$ is the effective susceptible fraction and $N_0$ is the total population along the disease-free trajectory. The infection rate $\lambda_u(t)$ varies due to both temporal variation in transmission and changes in the uninfected population composition induced by vaccination.

Let $p_{e,i}(t)$ denote the probability that the branching process, stopped upon reaching the outbreak threshold $m$, is in state $(e,i)$ at time $t$, given $(E(t_0),I(t_0))=(e_0,i_0)$. The state $(0,0)$ and the additional state corresponding to reaching the outbreak threshold are absorbing states. Following the approach in~\cite{allen2017primer}, the forward Kolmogorov differential equations (FKDEs) associated with events 1--4 in Table~\ref{tab:BPA_transitions} are given, for $e+i<m$, by
\begin{align}
\frac{dp_{e,i}(t)}{dt}
&=\sigma(e+1)p_{e+1,i-1}(t)+\mu(e+1)p_{e+1,i}(t)\nonumber\\
&\qquad+\lambda_u(t)i\,p_{e-1,i}(t)+(\gamma+\mu+\delta)(i+1)p_{e,i+1}(t)\nonumber\\
&\qquad-\bigl[(\sigma+\mu)e+(\lambda_u(t)+\gamma+\mu+\delta)i\bigr]p_{e,i}(t).
\label{eq:BPA_forward}
\end{align}

Let $p_m(t)$ denote the probability of reaching the outbreak threshold by time $t$. Then,
\begin{equation}
\frac{dp_m(t)}{dt}=\lambda_u(t)\sum_{e+i=m-1}i\,p_{e,i}(t).
\label{eq:BPA_forward_threshold}
\end{equation}
For $e_0+i_0<m$, the initial conditions are $p_{e_0,i_0}(t_0)=1$, with all other probabilities initially zero. The probability of reaching the outbreak threshold within a time horizon $T$ is thus given by $p_m(t_0+T)$. The derivation of the BPA and its numerical computation are provided in \ref{app:BPA}~Appendix.

%%%%%%%%%%%%%%%%%%%%%%%%%%%%%%%%%%%%%%%%%%%%%%%%%%%%
\subsection{Outcome measures}\label{sec:outcomes}
%%%%%%%%%%%%%%%%%%%%%%%%%%%%%%%%%%%%%%%%%%%%%%%%%%%%

We evaluate vaccination strategies using several epidemiological outcome measures. While the measures in (\ref{item:out_size}) are obtained from the deterministic model and those in (\ref{item:out_risk}) from the stochastic framework, we use both approaches in (\ref{item:out_prevention}) to distinguish outbreak prevention from mitigation. In (\ref{item:out_response}), we use the BPA to determine the vaccination reach and timing required to achieve a specified reduction in outbreak risk. Throughout, the subscript $u$ denotes a vaccination strategy, with $u=0$ corresponding to the reference scenario without a campaign.

\begin{enumerate}[(i)]

\item \label{item:out_size} Transmission potential and disease burden:

Using the next-generation matrix approach (\ref{app:outcomes}~Appendix), we obtain the basic reproduction number for a constant transmission rate $\beta$ as
\begin{equation}
\mathcal R_0=\frac{\beta\sigma}{(\sigma+\mu)(\gamma+\mu+\delta)}.
\end{equation}
For time-dependent transmission, we define the instantaneous basic and effective reproduction numbers as
\begin{equation}
\mathcal R_0(t)=\frac{\beta(t)\sigma}{(\sigma+\mu)(\gamma+\mu+\delta)},\qquad
\mathcal R_{v,u}(t)=\mathcal R_0(t)q_u(t),
\label{eq:R0t}
\end{equation}
where $q_u(t)$ is the effective susceptible fraction given in Eq.~\eqref{eq:BPA_infection_rate}. These quantities characterize instantaneous transmission potential rather than invasion thresholds for the periodic system.

The cumulative number of symptom onsets under strategy $u$ is given by
\begin{equation}
C_u(t)=\int_0^t\sigma E_u(s)\,ds,
\label{eq:cumulative_onsets}
\end{equation}
and the number of onsets averted relative to the reference scenario is given by
\begin{equation}
A_u(t)=C_0(t)-C_u(t).
\label{eq:onsets_averted}
\end{equation}

\item Outbreak risk:\label{item:out_risk}

We consider the probability of reaching an outbreak threshold of $m$ exposed and infectious individuals within a time horizon $T$:
\begin{equation}
P_{\mathrm{out},u}^{(m)}(t_0;T)=\mathbb P\left\{\max_{t_0\leq t\leq t_0+T}[E(t)+I(t)]\geq m\,\middle|\,(E(t_0),I(t_0))=(e_0,i_0)\right\}.
\label{eq:BPA_threshold}
\end{equation}
This probability is approximated using the FKDEs in Section~\ref{sec:bpa}, with $P_{\mathrm{out},u}^{(m)}(t_0;T)\approx p_m(t_0+T)$. The corresponding CTMC estimates are obtained from the proportion of independent sample paths reaching the outbreak threshold within $T$, with 95\% Wilson score confidence intervals~\cite{wilson1927probable} (\ref{app:outcomes}~Appendix). In the CTMC, cumulative symptom onsets are obtained by counting transitions from $E$ to $I$.

\item \label{item:out_prevention} Outbreak prevention and mitigation:

To distinguish the effects of vaccination on outbreak establishment and disease burden, we define the relative reductions
\begin{equation}
\begin{aligned}
\Delta_P(u;t_0,T) &= 1-\frac{P_{\mathrm{out},u}^{(m)}(t_0;T)}{P_{\mathrm{out},0}^{(m)}(t_0;T)},\\[2mm]
\Delta_C(u;t_0,T) &= 1-\frac{C_u(t_0+T)-C_u(t_0)}{C_0(t_0+T)-C_0(t_0)},
\end{aligned}
\label{eq:prevention_mitigation}
\end{equation}
where the outbreak probabilities are obtained from the BPA and cumulative onsets from the ODE model, using the same initial population composition, infection states, and time horizon. Both measures are defined when their denominators are positive.

\item \label{item:out_response} Critical vaccination reach and response delay:

For a desired relative reduction $\xi\in(0,1)$ in outbreak probability, let $p_{\mathrm{tar}}=(1-\xi)P_{\mathrm{out},0}^{(m)}(t_0;T)$, assuming $P_{\mathrm{out},0}^{(m)}(t_0;T)>0$. The critical first-dose vaccination reach is defined as
\begin{equation}
f_S^{\mathrm{crit}}(\tau_r)=\inf\left\{f_S\in[0,1):P_{\mathrm{out},u(\tau_r,f_S)}^{(m)}(t_0;T)\leq p_{\mathrm{tar}}\right\},
\label{eq:critical_reach}
\end{equation}
where $\tau_r$ is the response delay, with vaccination beginning at $t_0+\tau_r$ and all other campaign parameters held fixed. The target is unattainable at delay $\tau_r$ if this set is empty.

Since vaccination cannot prevent an outbreak threshold from being reached prior to campaign initiation,
\begin{equation}
\underbrace{P_{\mathrm{out},u(\tau_r,f_S)}^{(m)}(t_0;T)}_{\text{Outbreak risk under vaccination}}
\geq
\underbrace{P_{\mathrm{out},0}^{(m)}(t_0;\tau_r)}_{\text{Risk accumulated before vaccination}},
\qquad 0\leq\tau_r\leq T.
\label{eq:outbreak_risk_lower_bound}
\end{equation}
Thus, a theoretical upper bound on the feasible response delay is given by
\begin{equation}
\tau_{\max}=\inf\left\{\tau_r\in[0,T]:P_{\mathrm{out},0}^{(m)}(t_0;\tau_r)>p_{\mathrm{tar}}\right\},
\label{eq:point_of_no_return}
\end{equation}
beyond which the target cannot be achieved regardless of vaccination reach, since the outbreak risk accumulated before intervention alone exceeds the target probability.

\end{enumerate}

Using joint posterior draws from Bayesian estimation, we further examine how uncertainty in the estimated parameters affects the outcome measures and the vaccination requirements derived from them. For each posterior draw, the reference and vaccination scenarios are evaluated using the same parameter values and initial conditions.

%%%%%%%%%%%%%%%%%%%%%%%%%%%%%%%%
\section{Model calibration}\label{sec:calibration}
%%%%%%%%%%%%%%%%%%%%%%%%%%%%%%%%

\subsection{Data and initial conditions}\label{sec:data}

We calibrated the model to 166 daily counts of
outbreak-associated measles cases from January 20
through July 4, 2025 \cite{TexasDSHSMeaslesUpdate2025}.
The series contained 762 cases. We set $t=0$ at the
beginning of January 20 and $T_c=166$ at the end
of July 4. The modeled population, $N_0=6{,}132{,}444$, corresponds to the 37 counties reporting outbreak-associated cases. Initial population immunity was informed by age-specific population estimates, childhood vaccination coverage, and an assumed 95\% effective protection among adults. Although vaccination was part of the outbreak response \cite{TexasDSHS2025Outbreak}, the available monthly
pediatric vaccination records did not distinguish
between first and second doses \cite{TexasDSHSImmTrac2Administration}.
Estimating both vaccination schedules from aggregate
case counts would require separating changes in
susceptibility from concurrent changes in transmission. We therefore represented prior vaccination through the initial vaccinated compartments and fixed $\nu_1(t)=\nu_2(t)=0$ during the reference calibration. The estimated transmission profile may consequently
reflect some effects of historical public health
interventions. Subsequent analyses evaluate hypothetical vaccination
strategies under common calibrated transmission
conditions rather than reconstructing counterfactual
trajectories of the observed outbreak.
Details of data extraction and model initialization
are provided in \ref{app:data}~Appendix.
%%%%%%%%%%%%%%%%%%%%%%%%%%%%%%%%
\subsection{Parameterization and Bayesian estimation}\label{sec:estimation}
%%%%%%%%%%%%%%%%%%%%%%%%%%%%%%%%

Parameter values and their sources are summarized in Table~\ref{tab:param_values}. For the measles outbreak, we set $\omega=365$ days and use Bayesian inference to jointly estimate $\boldsymbol{\theta}=(\alpha_0,a,t_p,B_0,f_E,k_{\mathrm{day}})$, where $\alpha_0=\beta(0)q_0$ is the initial transmission--susceptibility product, $q_0$ is the initial effective susceptible fraction, $B_0=E_0+I_0$, and $f_E=E_0/B_0$. We parameterize transmission through $\alpha_0$ to account for its dependence on the assumed initial immunity. 

Assuming complete reporting, daily case counts are modeled as conditionally independent negative-binomial random variables with expected counts
\begin{equation}
m_d(\boldsymbol{\theta})=\int_d^{d+1}\sigma E(t;\boldsymbol{\theta})\,dt,
\label{eq:daily_expected_counts}
\end{equation}
for $d=0,\ldots,T_c-1$, and variance $m_d+m_d^2/k_{\mathrm{day}}$.
Posterior distributions are obtained using a differential evolution 
Metropolis algorithm (DEMetropolisZ) implemented in PyMC.
For the reference fit, we run four chains, each with 4,000 tuning 
iterations and 10,000 retained samples, and assess convergence using 
$\widehat{R}$ and effective sample sizes. Details of the prior 
distributions, likelihood, and posterior sampling are provided in 
\ref{app:estimation}~Appendix.

Beyond the calibration window, transmission follows Eq.~\eqref{eq:seasonal_beta}. For each posterior draw, we set the background transmission rate to $\beta_b=\bar\beta(1-a)$, corresponding to the minimum of the sinusoidal component. We set $\kappa=\ln(2)/10$ days$^{-1}$, corresponding to a decay half-life of 10 days, and $\ell=19$ days. These choices describe a decline in transmission following the observed outbreak and a gradual return to $\beta(0)$ at the start of the next period. They are modeling assumptions for the post-calibration period rather than quantities estimated from the data. 

\begin{table}[H]
\centering
\caption{Parameter values used in model calibration and numerical simulations.}
\label{tab:param_values}
\footnotesize
\renewcommand{\arraystretch}{1}
\setlength{\tabcolsep}{6pt}
\begin{tabular}{c l c c}
\toprule
\textbf{Symbol} & \textbf{Description} & \textbf{Value} & \textbf{95\% CrI or source}\\
\midrule
$N_0$ & Initial population & $6{,}132{,}444$ & Sec.~\ref{sec:data}\\
$\Lambda$ & Recruitment rate & $\mu N_0$ & Assumed\\
$\sigma$ & Progression rate & $1/10.5$ & \cite{CDCMeasles2025}\\
$\gamma$ & Recovery rate & $1/8$ & \cite{CDCMeasles2025}\\
$\mu$ & Natural mortality rate & $3.55\times10^{-5}$ & \cite{CDCStateLifeTables2022}\\
$\delta$ & Disease-induced mortality rate & $3.29\times10^{-4}$ & \cite{TexasDSHS2025Outbreak,CDCMeaslesDeath2026}\\
$\varepsilon_1$ & One-dose vaccine efficacy & $0.93$ & \cite{CDCMMR2026}\\
$\varepsilon_2$ & Two-dose vaccine efficacy & $0.97$ & \cite{CDCMMR2026}\\
\midrule
$\alpha_0^{\dagger}$ & Initial transmission--susceptibility product & $0.325$ & $[0.275,0.376]$\\
$a^{\dagger}$ & Seasonal amplitude & $0.875$ & $[0.821,0.916]$\\
$t_p^{\dagger}$ & Phase of the sinusoidal peak & $293.6$ & $[286.8,303.8]$\\
$B_0^{\dagger}$ & Initial infected population & $25.6$ & $[17.1,37.2]$\\
$f_E^{\dagger}$ & Exposed fraction of $B_0$ & $0.458$ & $[0.054,0.943]$\\
$k_{\mathrm{day}}^{\dagger}$ & Negative-binomial dispersion & $15.7$ & $[7.2,55.4]$\\
$\bar\beta^{\ddagger}$ & Mean of the sinusoidal component & $3.62$ & $[2.82,4.42]$\\
$\beta(0)^{\ddagger}$ & Initial transmission rate & $4.68$ & $[3.95,5.40]$\\
$E_0^{\ddagger}$ & Initial exposed population & $11.5$ & $[1.2,29.1]$\\
$I_0^{\ddagger}$ & Initial infectious population & $13.2$ & $[1.6,26.7]$\\
\midrule
$\omega$ & Period & $365$ & Assumed\\
$\beta_b$ & Background transmission rate & $\bar\beta(1-a)$ & Derived\\
$\kappa$ & Transmission decay rate & $\ln(2)/10$ & Assumed\\
$\ell$ & Return interval & $19$ & Assumed\\
\bottomrule
\end{tabular}

\vspace{1mm}
\begin{minipage}{\textwidth}
\scriptsize
Time is measured in days. $\dagger$ Estimated using Bayesian inference; $\ddagger$ derived for each posterior draw. Numerical values for estimated and derived quantities are posterior medians with equal-tailed 95\% credible intervals (CrI). The background transmission rate $\beta_b$ is evaluated for each posterior draw. Prior distributions are given in \ref{app:estimation}~Appendix.
\end{minipage}
\end{table}

%%%%%%%%%%%%%%%%%%%%%%%%%%%%%%%%
\subsection{Calibration results}\label{sec:calibration_results}
%%%%%%%%%%%%%%%%%%%%%%%%%%%%%%%%

\begin{figure}[H]
\centering
\includegraphics[width=0.7\textwidth]{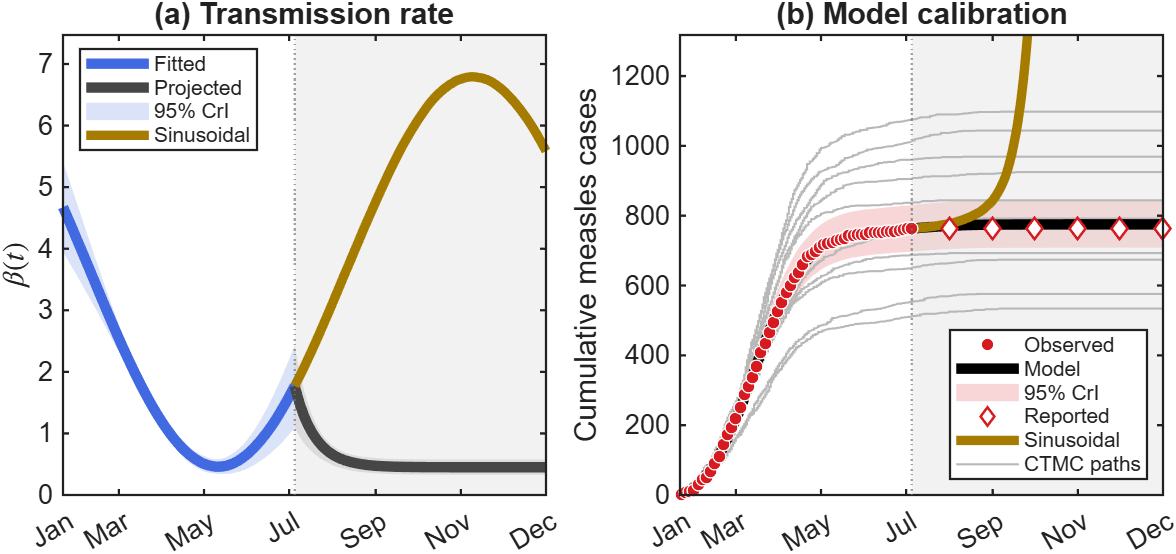}
\caption{\textbf{Model calibration to the 2025 Texas measles outbreak.} (a) Fitted and projected transmission rate, $\beta(t)$, given by Eq.~\eqref{eq:seasonal_beta}. (b) Observed and model-predicted cumulative measles cases, together with 10 CTMC sample paths (thin gray curves) generated using a representative joint posterior draw. Red circles denote observations used for calibration, and open red diamonds denote reported cumulative case totals at the end of each month. Thick curves represent posterior medians, and colored bands indicate pointwise 95\% credible intervals. Golden curves correspond to the uninterrupted sinusoidal continuation beyond the calibration window. The gray shaded region denotes the post-calibration period.}
\label{fig:calibration}
\end{figure}

Fig.~\ref{fig:calibration} demonstrates the model's ability to capture the 2025 Texas measles outbreak using the reported case data~\cite{CDC2026MeaslesCases}. The fitted transmission rate (blue) declines from January to mid-May before increasing toward the end of the calibration window (Fig.~\ref{fig:calibration}(a)). However, extending the fitted sinusoidal component beyond the calibration window (gold) leads to a substantial increase in transmission and an overestimation of cumulative incidence. In contrast, the projected cumulative incidence under the piecewise transmission function (black) remains consistent with the reported outbreak totals (open red diamonds) through the end of 2025 (Fig.~\ref{fig:calibration}(b)). Therefore, in the subsequent numerical analyses, we use the piecewise transmission function in Eq.~\eqref{eq:seasonal_beta} and joint posterior draws to account for uncertainty in the estimated parameters and initial conditions. Posterior predictive checks, sampling diagnostics, and calibration sensitivity analyses are provided in \ref{app:calibration}~Appendix.

%%%%%%%%%%%%%%%%%%%%%%%%%%%%%%%%%%%%%%%%%%%%%%%%%%%%
\section{Numerical results}\label{sec:results}
%%%%%%%%%%%%%%%%%%%%%%%%%%%%%%%%%%%%%%%%%%%%%%%%%%%%

Using the calibrated model, we investigate the effects of reactive vaccination on outbreak prevention and mitigation. We first compare outbreak probabilities obtained from the BPA and CTMC and examine the effects of vaccination timing and reach on outbreak probability and disease burden. We then determine the critical vaccination reach required to achieve specified reductions in outbreak probability and examine the theoretical limits on response delay. We further investigate the effects of vaccine availability and dose allocation, as well as the long-term benefits of repeated vaccination campaigns. Finally, we perform a global sensitivity analysis to identify the parameters that most strongly influence outbreak prevention and mitigation.

\subsection{Effects of vaccination timing and reach on outbreak probability}\label{sec:prevention_mitigation}

\begin{figure}[H]
\centering
\includegraphics[width=0.75\textwidth]{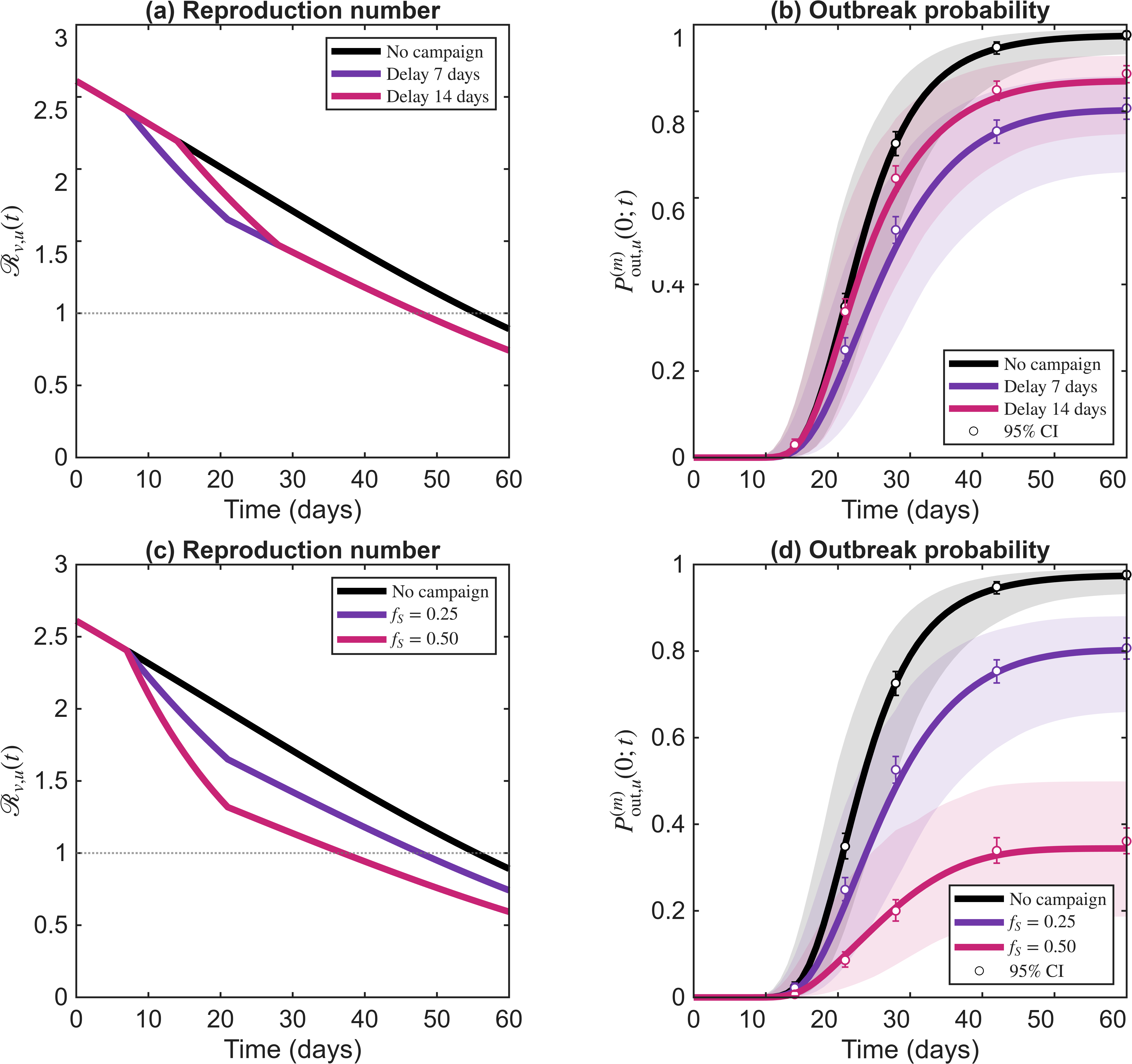}
\caption{\textbf{Effects of the timing and reach of reactive vaccination on transmission potential and outbreak probability.} (a) The instantaneous effective reproduction number, $\mathcal{R}_{v,u}(t)$, and (b) the corresponding outbreak probability, $P_{\mathrm{out},u}^{(m)}(0;t)$, for vaccination campaigns initiated 7 and 14 days after the beginning of the modeled outbreak, with $f_S=0.25$. (c) The instantaneous effective reproduction number and (d) the corresponding outbreak probability for vaccination campaigns initiated 7 days after the beginning of the modeled outbreak, with $f_S=0.25$ and $f_S=0.50$. Throughout, $d_v=14$ days, $f_V=0$, and $m=100$. Black curves represent the reference scenario without a vaccination campaign. Solid curves are obtained using a representative joint posterior draw, while shaded regions in (b) and (d) represent the pointwise 95\% posterior credible intervals obtained using the BPA. Open circles represent outbreak probabilities estimated from 1000 CTMC sample paths, with error bars indicating 95\% Wilson confidence intervals. The horizontal dotted lines in (a) and (c) indicate $\mathcal{R}_{v,u}(t)=1$.}
\label{fig:reactive_vaccination}
\end{figure}

In the absence of vaccination, $\mathcal{R}_{v,0}(t)$ decreases gradually due to the temporal variation in transmission, while the probability of reaching the outbreak threshold ($m=100$), $P_{\mathrm{out},0}^{(m)}(0;t)$, increases and approaches 1. For vaccination campaigns targeting 25\% of susceptible individuals ($f_S=0.25$), initiating vaccination 7 days after outbreak introduction results in a lower outbreak probability than initiating vaccination after 14 days (Fig.~\ref{fig:reactive_vaccination}(a,b)). Interestingly, although the values of $\mathcal{R}_{v,u}(t)$ under the two vaccination strategies coincide following the completion of both campaigns, the corresponding outbreak probabilities remain different. This illustrates that outbreak probability depends not only on the current level of transmission but also on the transmission dynamics preceding and during vaccination.

For a fixed response delay of 7 days, increasing vaccination reach from 25\% ($f_S=0.25$) to 50\% ($f_S=0.50$) further reduces both $\mathcal{R}_{v,u}(t)$ and $P_{\mathrm{out},u}^{(m)}(0;t)$ (Fig.~\ref{fig:reactive_vaccination}(c,d)). Across the vaccination scenarios considered, the outbreak probabilities obtained using the BPA are generally in close agreement with those estimated from the CTMC simulations (Fig.~\ref{fig:reactive_vaccination}(b,d)). Given this agreement and the computational efficiency of the BPA, we use this approximation to evaluate outbreak probability in the subsequent analyses.

\subsection{Effects of response delay on outbreak prevention and mitigation}

While the results in Section~\ref{sec:prevention_mitigation} demonstrate the benefits of early intervention and greater vaccination reach, an important question is to what extent increasing vaccination reach can compensate for delayed intervention. This motivates a more systematic investigation of the joint effects of response delay and vaccination reach on outbreak prevention and mitigation, with particular emphasis on the vaccination reach required to achieve a prescribed reduction in outbreak probability and the limitations imposed by delayed intervention.

\begin{figure}[H]
\centering
\includegraphics[width=\textwidth]{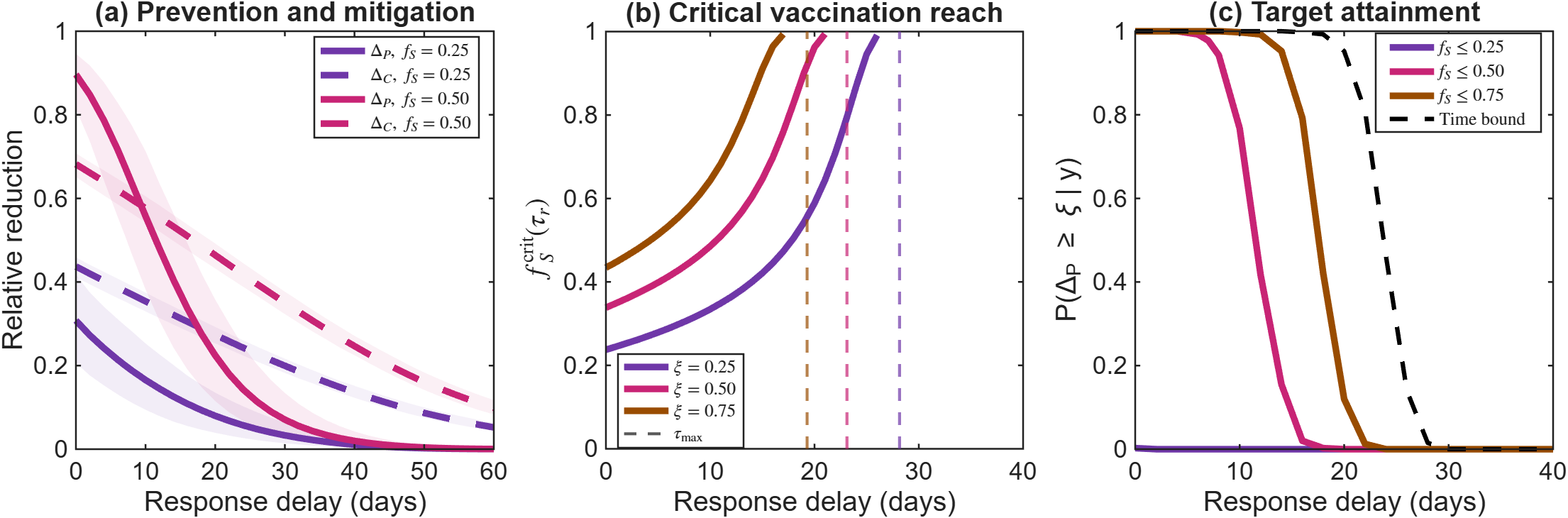}
\caption{\textbf{Effects of response delay on outbreak prevention and mitigation.} (a) Relative reductions in outbreak probability ($\Delta_P$) and cumulative symptom onsets ($\Delta_C$) for vaccination reaches of $f_S=0.25$ and $f_S=0.50$. Solid and dashed curves represent posterior medians of $\Delta_P$ and $\Delta_C$, respectively, with shaded regions indicating pointwise 95\% credible intervals. (b) Critical vaccination reach, $f_S^{\mathrm{crit}}(\tau_r)$, for prescribed reductions in outbreak probability of $\xi=0.25$, $0.50$, and $0.75$, obtained using a representative joint posterior draw. Vertical dashed lines indicate the corresponding theoretical upper bounds on response delay, $\tau_{\max}$. (c) Posterior probability of achieving a 50\% reduction in outbreak probability ($\xi=0.50$) under different constraints on vaccination reach. The black dashed curve represents the posterior probability of satisfying the necessary timing condition. Throughout, $t_0=0$, $T=166$ days, $d_v=14$ days, $f_V=0$, and $m=100$.}
\label{fig:target}
\end{figure}

Fig.~\ref{fig:target}(a) illustrates the effects of response delay on the relative reductions in outbreak probability ($\Delta_P$) and cumulative symptom onsets ($\Delta_C$). Although both measures decrease with increasing response delay, the reduction in outbreak probability diminishes more rapidly than the reduction in disease burden. For a vaccination reach of $f_S=0.50$, early intervention results in a greater relative reduction in outbreak probability than in cumulative symptom onsets, whereas the opposite is observed as vaccination is delayed. Interestingly, even when the reduction in outbreak probability becomes negligible, vaccination continues to reduce the cumulative number of symptom onsets. These results suggest that the window of opportunity for outbreak prevention is considerably shorter than that for disease burden reduction.

The critical vaccination reach, $f_S^{\mathrm{crit}}(\tau_r)$, increases nonlinearly with response delay, with a greater vaccination reach required to achieve larger reductions in outbreak probability (Fig.~\ref{fig:target}(b)). For each prescribed reduction, the target becomes unattainable before the corresponding theoretical upper bound on response delay, $\tau_{\max}$, is reached. This distinction arises because $\tau_{\max}$ is determined solely by the probability of reaching the outbreak threshold prior to vaccination, whereas the actual feasibility of achieving the target also depends on the vaccination dynamics following campaign initiation. Thus, increasing vaccination reach can compensate for delayed intervention only within a limited response window.

Accounting for uncertainty in the estimated parameters and initial conditions, we further examine the posterior probability of achieving a prescribed reduction in outbreak probability under different constraints on vaccination reach (Fig.~\ref{fig:target}(c)). When vaccination reach is limited to 25\%, the posterior probability of achieving a 50\% reduction in outbreak probability remains close to zero, even in the absence of response delay. Increasing the available vaccination reach extends the period over which the target remains attainable. However, the probability of achieving the target declines rapidly with response delay, well before the corresponding probability associated with the theoretical timing bound approaches zero. These results highlight the limitations imposed by both insufficient vaccination reach and delayed intervention.

To examine the robustness of these findings, we varied the outbreak threshold, initial infected population, and evaluation horizon (Fig.~\ref{fig:robustness}). Increasing the outbreak threshold or reducing the initial infected population extends the window of opportunity for outbreak prevention, whereas the relative reduction in disease burden is less sensitive to these changes. The results are also largely insensitive to the evaluation horizons considered. Across all scenarios, vaccination retains benefits in reducing disease burden after its effectiveness in outbreak prevention has substantially diminished.

%%%%%%%%%%%%%%%%%%%%%%%%%%%%%%%%%%%%%%%%%%%%%%%%%%%%
\subsection{Effects of logistical constraints on outbreak probability}\label{sec:vaccine_allocation}
%%%%%%%%%%%%%%%%%%%%%%%%%%%%%%%%%%%%%%%%%%%%%%%%%%%%

In the preceding analyses, we considered vaccination campaigns targeting susceptible individuals only ($f_V=0$). However, the effectiveness of reactive vaccination under practical constraints depends not only on when vaccination begins but also on the availability of vaccine doses, their allocation, and how rapidly they can be administered. Let $D$ denote the total number of available vaccine doses and $\rho\in[0,1]$ denote the proportion allocated to first doses, so that $\rho D$ and $(1-\rho)D$ doses are allocated to susceptible and one-dose vaccinated individuals, respectively. For a campaign initiated at $t_v=t_0+\tau_r$, the corresponding vaccination reaches along the disease-free trajectory are given by
\begin{equation}
f_S=\frac{\rho D}{S_u(t_v)},\qquad f_V=\frac{(1-\rho)D}{V_{1,u}(t_v)},
\label{eq:dose_allocation}
\end{equation}
where we consider allocations satisfying $f_S,f_V\in[0,1)$.

\begin{figure}[H]
\centering
\includegraphics[width=\textwidth]{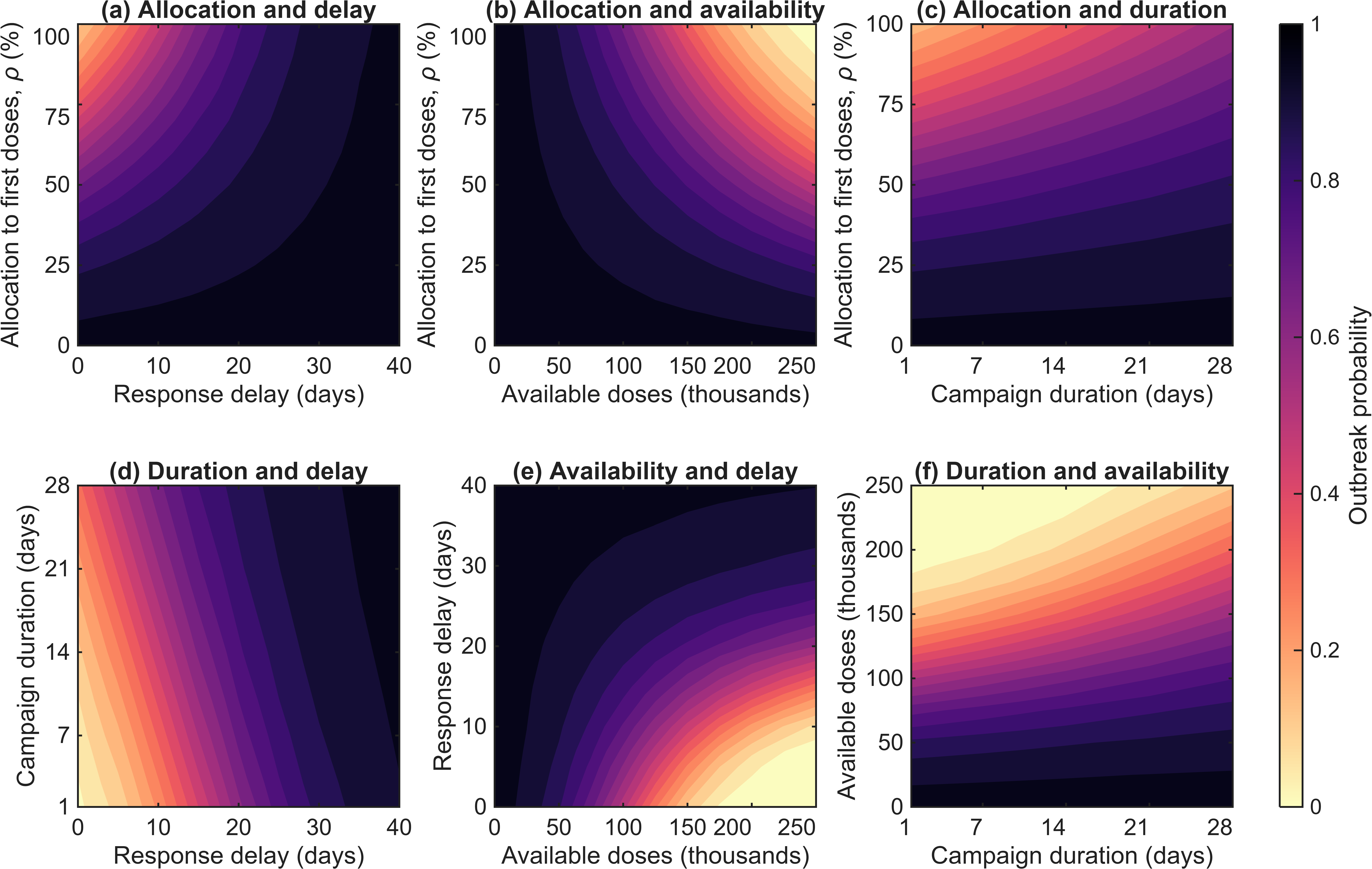}
\caption{\textbf{Effects of logistical constraints on outbreak probability.} Outbreak probability, $P_{\mathrm{out},u}^{(m)}(0;T)$, as a function of (a) dose allocation and response delay, with $D=150{,}000$ and $d_v=14$ days; (b) dose allocation and vaccine availability, with $\tau_r=7$ days and $d_v=14$ days; (c) dose allocation and campaign duration, with $D=150{,}000$ and $\tau_r=7$ days; (d) campaign duration and response delay, with $D=150{,}000$ and $\rho=1$; (e) vaccine availability and response delay, with $\rho=1$ and $d_v=14$ days; and (f) campaign duration and vaccine availability, with $\rho=1$ and $\tau_r=7$ days. Throughout, $T=166$ days and $m=100$. The outbreak probabilities are obtained using the BPA for a representative joint posterior draw.}
\label{fig:vaccine_allocation}
\end{figure}

Allocating a greater proportion of available vaccine doses to susceptible individuals consistently results in a lower outbreak probability across the response delays, vaccine supplies, and campaign durations considered (Fig.~\ref{fig:vaccine_allocation}(a--c)). This can be attributed to the greater additional protection conferred by the first dose relative to that conferred by the second dose under the assumed vaccine efficacies. However, the differences in outbreak probability between allocation strategies diminish as vaccination is delayed or prolonged. Substantial reductions in outbreak probability can also be achieved through mixed allocation strategies when vaccine availability is sufficiently large (Fig.~\ref{fig:vaccine_allocation}(b)).

In addition to the timing of campaign initiation, the duration over which available doses are administered plays an important role in determining outbreak probability (Fig.~\ref{fig:vaccine_allocation}(d)). For a fixed vaccine supply, shortening the campaign duration allows vaccination to be delivered more rapidly and can partially compensate for delays in campaign initiation. However, the benefits of shortening campaign duration diminish as the response is further delayed. Similarly, increasing vaccine availability becomes progressively less effective as response delay increases (Fig.~\ref{fig:vaccine_allocation}(e)). These results are consistent with the theoretical limitations on response delay identified in Section~\ref{sec:prevention_mitigation}.

The benefits of increasing vaccine availability also depend on the duration of the vaccination campaign (Fig.~\ref{fig:vaccine_allocation}(f)). For a given vaccine supply, shorter campaigns result in lower outbreak probabilities, while greater vaccine availability can partially compensate for longer campaign durations. Together, these results illustrate that the effectiveness of reactive vaccination depends on the interplay between vaccine availability, dose allocation, response timing, and the rate at which available doses can be administered.

%%%%%%%%%%%%%%%%%%%%%%%%%%%%%%%%%%%%%%%%%%%%%%%%%%%%
\subsection{Long-term effects of repeated vaccination campaigns}\label{sec:repeated_vaccination}
%%%%%%%%%%%%%%%%%%%%%%%%%%%%%%%%%%%%%%%%%%%%%%%%%%%%

We now investigate the long-term effects of repeated vaccination campaigns as formulated in Eq.~\eqref{eq:campaign}, assuming a recurring transmission pattern and annual introductions of $e_0$ exposed and $i_0$ infectious individuals at times $k\omega$, for $k=0,1,\ldots,9$. Demographic turnover is accounted for in the deterministic model throughout the ten-year period.

\begin{figure}[H]
\centering
\includegraphics[width=\textwidth]{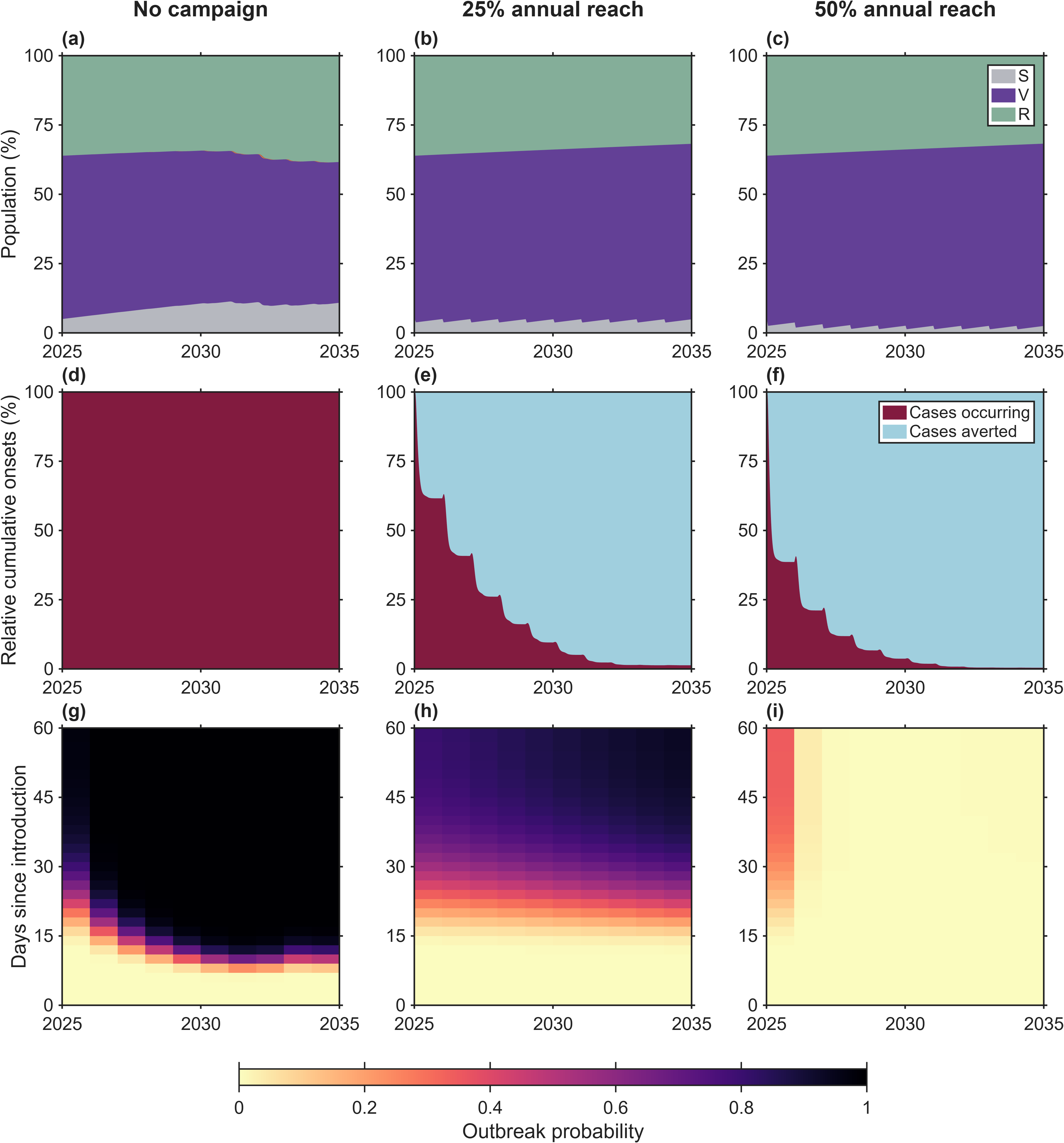}
\caption{\textbf{Long-term effects of repeated vaccination campaigns on population composition, disease burden, and outbreak probability.} (a--c) Proportions of susceptible ($S$), vaccinated ($V=V_1+V_2$), and recovered ($R$) individuals over time. (d--f) Relative proportions of cumulative symptom onsets occurring and averted compared to the reference scenario without vaccination campaigns. (g--i) Outbreak probability during the first 60 days following each annual introduction, obtained using the BPA conditional on the corresponding population composition. The columns correspond to $f_S=0$, $0.25$, and $0.50$, respectively. Infection is introduced at times $k\omega$, for $k=0,1,\ldots,9$, with $\tau_r=7$ days, $d_v=14$ days, $f_V=0$, and $m=100$. Over the ten-year period, the numbers of symptom onsets averted, $A_u(10\omega)$, are approximately 418,365 (98.68\%) and 422,115 (99.57\%) for $f_S=0.25$ and $f_S=0.50$, respectively. All results are obtained using a representative joint posterior draw.}
\label{fig:repeated_vaccination}
\end{figure}

In the absence of vaccination campaigns, the proportion of susceptible individuals initially increases due to demographic turnover, whereas repeated vaccination campaigns limit the accumulation of susceptible individuals (Fig.~\ref{fig:repeated_vaccination}(a--c)). The benefits of repeated vaccination campaigns in reducing cumulative disease burden become increasingly apparent over successive years (Fig.~\ref{fig:repeated_vaccination}(d--f)).

However, the substantial reductions in cumulative disease burden are not necessarily accompanied by corresponding reductions in outbreak probability. To examine the effects of changes in population composition on outbreak risk, we apply the BPA following each annual introduction in isolation, conditional on the population composition obtained from the deterministic model (Fig.~\ref{fig:repeated_vaccination}(g--i)). In the absence of vaccination campaigns, the replenishment of susceptible individuals initially leads to an increase in outbreak probability. For $f_S=0.25$, repeated vaccination campaigns limit the replenishment of susceptible individuals but are insufficient to progressively reduce outbreak probability. In contrast, for $f_S=0.50$, the accumulation of vaccine-induced immunity leads to a substantial reduction in outbreak probability following successive introductions. These results suggest that the vaccination reach required to achieve sustained reductions in outbreak probability may be considerably greater than that required to reduce disease burden.

\subsection{Global sensitivity analysis}\label{sec:gsa}

To examine the relative importance of model and vaccination parameters in outbreak prevention and mitigation, we perform a variance-based global sensitivity analysis using Sobol sensitivity indices. For an outcome measure $Y\in\{\Delta_P,\Delta_C\}$ and independently sampled parameters, the first-order and total-order sensitivity indices associated with parameter $\theta_i$ are given by
\begin{equation}
S_i=\frac{\operatorname{Var}_{\theta_i}\left[\mathbb{E}(Y\mid\theta_i)\right]}{\operatorname{Var}(Y)},\qquad
S_{T_i}=1-\frac{\operatorname{Var}_{\boldsymbol{\theta}_{\sim i}}\left[\mathbb{E}(Y\mid\boldsymbol{\theta}_{\sim i})\right]}{\operatorname{Var}(Y)},
\label{eq:sobol_indices}
\end{equation}
where $\boldsymbol{\theta}_{\sim i}$ denotes the vector of sampled parameters excluding $\theta_i$. While $S_i$ measures the contribution of $\theta_i$ alone to the variance of $Y$, $S_{T_i}$ also accounts for its interactions with other parameters. The indices are estimated using the Jansen estimators~\cite{jansen1999analysis}, with details of the sampling procedure and parameter ranges provided in \ref{app:gsa}~Appendix.

\begin{figure}[H]
\centering
\includegraphics[width=0.85\textwidth]{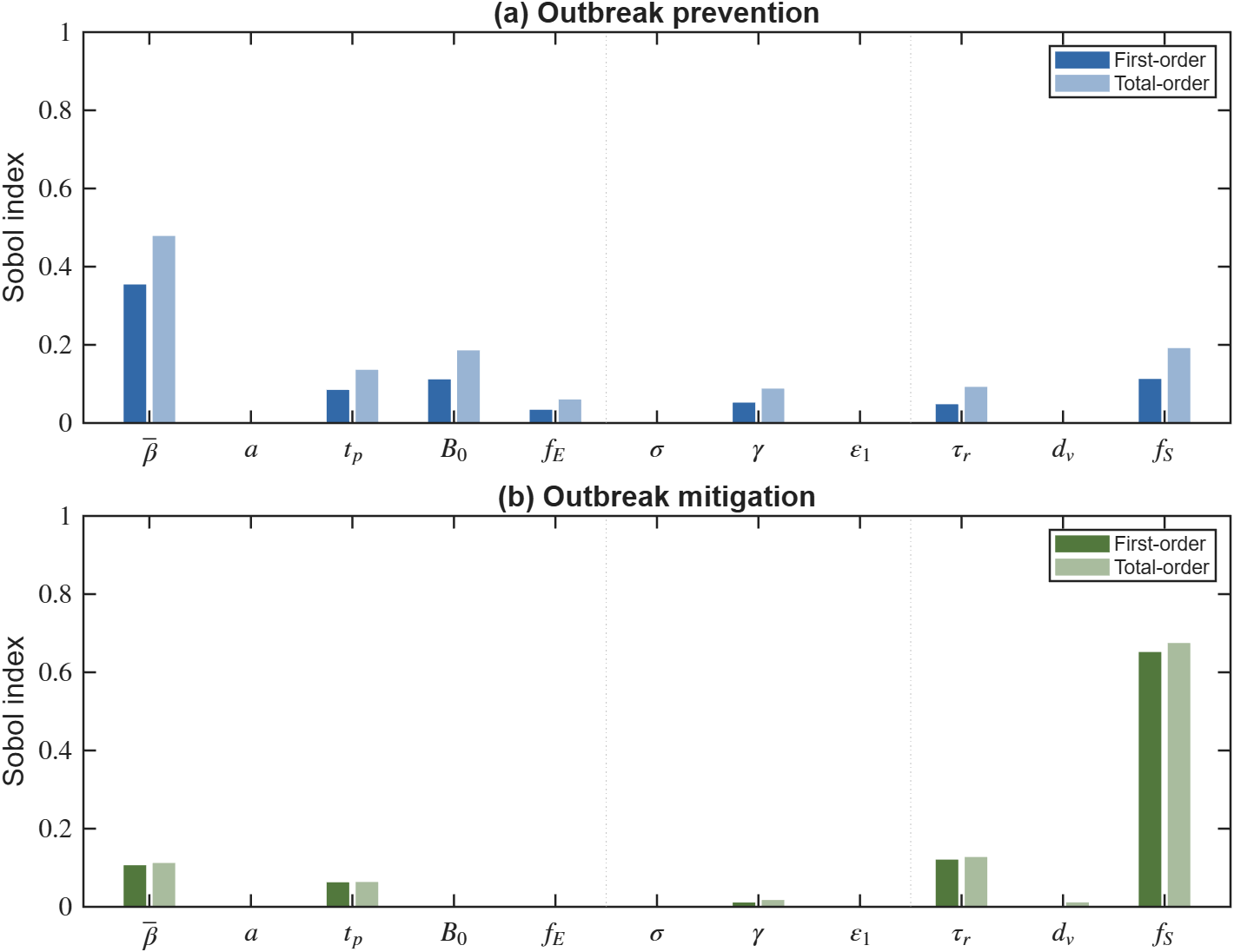}
\caption{\textbf{Global sensitivity analysis of outbreak prevention and mitigation.} First-order ($S_i$) and total-order ($S_{T_i}$) Sobol sensitivity indices for (a) the relative reduction in outbreak probability ($\Delta_P$) and (b) the relative reduction in cumulative symptom onsets ($\Delta_C$). The vertical dotted lines separate the transmission and initial-condition parameters, biological parameters, and vaccination parameters. For visual clarity, sensitivity indices with absolute values below $0.01$ are not displayed. Throughout, $T=166$ days, $m=100$, and $f_V=0$.}
\label{fig:gsa}
\end{figure}

Fig.~\ref{fig:gsa} reveals contrasting sensitivity patterns for outbreak prevention and mitigation. Among the parameters considered, $\bar{\beta}$ contributes most to the variation in $\Delta_P$, followed by vaccination reach ($f_S$) and the initial infected population ($B_0$), based on their total-order indices. The differences between the first-order and total-order indices indicate that interactions among these and other parameters contribute considerably to the variation in outbreak prevention. In contrast, vaccination reach is the dominant parameter influencing $\Delta_C$, followed by response delay ($\tau_r$) and $\bar{\beta}$, with relatively small differences between the corresponding first-order and total-order indices.

These results complement the preceding numerical analyses by highlighting the dependence of outbreak prevention on the interplay between epidemiological conditions and vaccination strategies, whereas disease burden reduction is more strongly influenced by vaccination reach over the parameter ranges considered.

%%%%%%%%%%%%%%%%%%%%%%%%%%%%%%%%
\section{Discussion}
\label{sec:discussion}
%%%%%%%%%%%%%%%%%%%%%%%%%%%%%%%%

Reactive vaccination provides an opportunity to limit disease transmission following the introduction of infection, particularly in populations with insufficient immunity. However, the extent to which such interventions can prevent outbreak establishment or reduce the resulting disease burden depends on both the epidemiological conditions and the constraints under which vaccination is implemented. Using the 2025 Texas measles outbreak as a case study, we developed a Bayesian--stochastic framework to examine what can be achieved through reactive vaccination and the extent to which increasing vaccination reach can compensate for delayed intervention.

An important finding of this study is that the effects of reactive vaccination on outbreak probability cannot be inferred solely from its effects on the instantaneous reproduction number. Vaccination strategies resulting in the same transmission potential following campaign completion may nevertheless lead to considerably different outbreak probabilities due to differences in the transmission dynamics preceding and during vaccination. These results further demonstrate the value of threshold-based measures of outbreak risk in temporally varying environments~\cite{kaye2025quantifying}.

The opportunity for outbreak prevention can diminish more rapidly with response delay than that for disease burden reduction. The relative opportunities for prevention and mitigation depend on the outbreak threshold and the initial infected population. As a result, vaccination may remain beneficial in reducing disease burden even when its potential to prevent a substantial outbreak has largely diminished.

Previous modeling studies have demonstrated that the benefits of reactive vaccination depend strongly on response timing and the population targeted for vaccination~\cite{bonacic2012effectiveness,grais2008time}. Our results extend these studies by identifying the extent to which increasing vaccination reach can compensate for delayed intervention. For a prescribed reduction in outbreak probability, we establish a theoretical upper bound on the feasible response delay that is independent of vaccination reach. In practice, the feasible response window may be considerably shorter due to constraints on vaccine availability and delivery. While recent modeling work on the 2025 Texas measles outbreak has examined the effects of interventions on disease burden~\cite{oraby2026measles}, we focus on the feasibility of outbreak prevention targets and establish theoretical limits on what reactive vaccination can achieve under delayed intervention.

The effectiveness of reactive vaccination also depends on how available doses are allocated and how rapidly they are administered. Under the assumed vaccine efficacies, allocating doses to unvaccinated susceptible individuals provides greater reductions in outbreak probability than administering additional doses to previously vaccinated individuals. However, when vaccine availability is sufficiently large, substantial reductions in outbreak probability can also be achieved by allocating doses to both groups. Increasing vaccine availability and shortening campaign duration can partially compensate for delayed intervention, emphasizing the importance of both initiating vaccination early and delivering available doses rapidly.

Our long-term analyses indicate that repeated vaccination campaigns can considerably reduce cumulative disease burden without necessarily achieving sustained reductions in outbreak probability. Achieving both objectives may require vaccination campaigns targeting a larger proportion of the remaining susceptible population. These findings are particularly relevant to efforts to regain and sustain measles elimination in the United States, where reactive vaccination can complement routine immunization by reducing existing gaps in population immunity.

The global sensitivity analysis further reveals contrasting patterns for outbreak prevention and mitigation. While transmission intensity, vaccination reach, and the initial infected population contribute considerably to variation in the effectiveness of outbreak prevention, vaccination reach is the dominant factor influencing disease burden reduction  under the epidemiological conditions informed by the outbreak data. These findings suggest that vaccination requirements for outbreak prevention are more sensitive to the epidemiological conditions under which an intervention is implemented.

Our framework assumes homogeneous mixing and immediate vaccine-induced protection. Incorporating age-dependent contact patterns, spatial variation in population immunity, and delays in vaccine-induced protection could further refine the estimated vaccination requirements. The quantitative results also depend on the assumed initial population immunity and reporting process. The long-term analyses are intended to illustrate the effects of repeated vaccination campaigns under a recurring transmission pattern and in the absence of routine immunization, rather than to predict future measles incidence or the timing of elimination.

Although the numerical results are specific to measles, the distinction between outbreak prevention and mitigation and the theoretical limitations imposed by response delay are relevant to other infectious diseases for which reactive vaccination is considered. The BPA enables vaccination requirements to be evaluated across a wide range of intervention scenarios without relying on repeated stochastic simulations. More generally, our framework provides a means of assessing what can be achieved through reactive vaccination under epidemiological uncertainty and practical constraints.

\section*{Statements and Declarations}

\noindent\textbf{Funding.} The authors received no external funding for this work.

\medskip
\noindent\textbf{Competing interests.} The authors have declared that no competing interests exist.

\medskip
\noindent\textbf{Data and code availability.} The measles incidence data used in this study were obtained from publicly available reports of the Texas Department of State Health Services \cite{TexasDSHSMeaslesUpdate2025}. The processed data and codes used to generate the results are provided as Supporting Information for peer review and will be made publicly available on GitHub upon publication.

\small
\setlength{\bibsep}{0pt}
\bibliographystyle{unsrt}
\bibliography{bibfile}

@inproceedings{hridoy2024data,
  title={Data-driven modeling of seasonal dengue dynamics in Bangladesh: A Bayesian-stochastic approach},
  author={Hridoy, Mahmudul Bari and Mustaquim, SM},
  booktitle={2024 16th Biomedical Engineering International Conference (BMEiCON)},
  pages={1--5},
  year={2024},
  organization={IEEE}
}

@misc{TexasDSHSMeaslesUpdate2025,
  author       = {Shetty, Varun},
  title        = {Measles Update},
  year         = {2025},
  month        = oct,
  howpublished = {Texas Department of State Health Services},
  note         = {Presentation dated October 9, 2025.
                  Daily outbreak epidemic curve on page 15},
  url          = {https://www.dshs.texas.gov/sites/default/files/IDCU/about/TaskForceID/docs/agenda-item-4-measles-update.pdf}
}

@article{ibrahim2023stability,
  title={Stability and threshold dynamics in a seasonal mathematical model for measles outbreaks with double-dose vaccination},
  author={Ibrahim, Mahmoud A and D{\'e}nes, Attila},
  journal={Mathematics},
  volume={11},
  number={8},
  pages={1791},
  year={2023},
  publisher={MDPI}
}

@article{hridoy2025investigating,
  title={Investigating seasonal disease emergence and extinction in stochastic epidemic models},
  author={Hridoy, Mahmudul Bari and Allen, Linda JS},
  journal={Mathematical Biosciences},
  volume={381},
  pages={109383},
  year={2025},
  publisher={Elsevier}
}

@misc{CDCMMR2026,
  author       = {{Centers for Disease Control and Prevention}},
  title        = {Measles Vaccine Recommendations},
  year         = {2026},
  month        = mar,
  organization = {National Center for Immunization and Respiratory Diseases},
  publisher    = {Centers for Disease Control and Prevention}}

@misc{CDCMeasles2025,
  author       = {{Centers for Disease Control and Prevention}},
  title        = {Measles Clinical Diagnosis Fact Sheet},
  year         = {2025},
  month        = may,
  organization = {National Center for Immunization and Respiratory Diseases,
                  Division of Viral Diseases},
  publisher    = {Centers for Disease Control and Prevention}}

@article{CDCStateLifeTables2022,
  author  = {Arias, Elizabeth and Xu, Jiaquan and
             Tejada-Vera, Betzaida and Bastian, Brigham},
  title   = {U.S. State Life Tables, 2022},
  journal = {National Vital Statistics Reports},
  year    = {2025},
  volume  = {74},
  number  = {12},
  pages   = {1--18},
  publisher = {National Center for Health Statistics},
  doi     = {10.15620/cdc/174620}
}

@misc{CDCMeaslesDeath2026,
  author       = {{Centers for Disease Control and Prevention}},
  title        = {Measles Can Be Serious: Death},
  year         = {2026},
  month        = may,
  organization = {National Center for Immunization and Respiratory Diseases,
                  Division of Viral Diseases},
  publisher    = {Centers for Disease Control and Prevention}}

@misc{TexasDSHS2025Outbreak,
  author       = {{Texas Department of State Health Services}},
  title        = {Texas Announces End of West Texas Measles Outbreak},
  year         = {2025},
  month        = aug,
  day          = {18},
  organization = {Texas Department of State Health Services}
}

@misc{TexasDSHSImmTrac2Administration,
  author = {{Texas Department of State Health Services}},
  title = {{Texas Immunization Registry (ImmTrac2):
            Vaccination Administration Data}},
  year = {2026},
  howpublished = {Texas Program Data},
  url = {https://www.dshs.texas.gov/immunizations/data/program-data},
  note = {Vaccination administration workbook,
          Pediatric MMR series. Downloaded December 29, 2026}
}

@misc{CDC2026MeaslesCases,
  author = {{Centers for Disease Control and Prevention}},
  title  = {Measles Cases and Outbreaks},
  year   = {2026},
  month  = sep,
  url    = {https://www.cdc.gov/measles/data-research/index.html},
  note   = {Updated September 11, 2026. Accessed September 15, 2026}
}

@article{wilson1927probable,
  title={Probable inference, the law of succession, and statistical inference},
  author={Wilson, Edwin B},
  journal={Journal of the American Statistical Association},
  volume={22},
  number={158},
  pages={209--212},
  year={1927},
  publisher={Taylor \& Francis}
}

@article{allen2021stochastic,
  title={Stochastic models of infectious diseases in a periodic environment with application to cholera epidemics},
  author={Allen, Linda JS and Wang, Xueying},
  journal={Journal of Mathematical Biology},
  volume={82},
  number={6},
  pages={48},
  year={2021},
  publisher={Springer}
}

@article{hridoy2025exploration,
  author  = {Hridoy, Mahmudul Bari},
  title   = {An exploration of modeling approaches for capturing seasonal transmission in stochastic epidemic models},
  journal = {Mathematical Biosciences and Engineering},
  year    = {2025},
  volume  = {22},
  number  = {2},
  pages   = {324--354},
  doi     = {10.3934/mbe.2025013}
}

@article{thakkar2019decreasing,
  title={Decreasing measles burden by optimizing campaign timing},
  author={Thakkar, Niket and Gilani, Syed Saqlain Ahmad and Hasan, Quamrul and McCarthy, Kevin A},
  journal={Proceedings of the National Academy of Sciences},
  volume={116},
  number={22},
  pages={11069--11073},
  year={2019},
  publisher={National Academy of Sciences}
}

@article{farrington2003branching,
  title={Branching process models for surveillance of infectious diseases controlled by mass vaccination},
  author={Farrington, CP and Kanaan, MN and Gay, NJ},
  journal={Biostatistics},
  volume={4},
  number={2},
  pages={279--295},
  year={2003},
  publisher={Oxford University Press}
}

@article{hridoy2025infectious,
  title={Infectious Disease Dynamics in Heterogeneous Populations: Stochastic, Seasonal, and Structured Epidemic Models with Intervention Strategies},
  author={Hridoy, Mahmudul Bari},
  year={2025}
}

@article{allen2017primer,
  title={A primer on stochastic epidemic models: Formulation, numerical simulation, and analysis},
  author={Allen, Linda J. S.},
  journal={Infectious Disease Modelling},
  volume={2},
  number={2},
  pages={128--142},
  year={2017},
  publisher={Elsevier},
  doi={10.1016/j.idm.2017.03.001}
}

@article{jansen1999analysis,
  title   = {Analysis of variance designs for model output},
  author  = {Jansen, Michiel J. W.},
  journal = {Computer Physics Communications},
  volume  = {117},
  number  = {1--2},
  pages   = {35--43},
  year    = {1999},
  doi     = {10.1016/S0010-4655(98)00154-4}
}

@misc{cdc_measles,
  author = {{Centers for Disease Control and Prevention}},
  title = {Clinical Overview of Measles},
  year = {2026},
  month = nov,
  url = {https://www.cdc.gov/measles/hcp/clinical-overview/index.html},
  note = {Accessed on 28 December 2026}
}

@misc{ictv_paramyxoviridae,
  author = {{International Committee on Taxonomy of Viruses}},
  title = {Family: {Paramyxoviridae}},
  howpublished = {ICTV Report on Virus Taxonomy},
  url = {https://ictv.global/report/chapter/paramyxoviridae/paramyxoviridae},
  note = {Accessed on 28 December 2026}
}

@misc{who_measles,
  author = {{World Health Organization}},
  title  = {Measles},
  year   = {2026},
  month  = nov,
  url    = {https://www.who.int/news-room/fact-sheets/detail/measles},
  note   = {Accessed on 28 December 2026}
}

@article{lessler2016impact,
  title   = {Impact on epidemic measles of vaccination campaigns triggered by disease outbreaks or serosurveys: A modeling study},
  author  = {Lessler, Justin and Metcalf, C. Jessica E. and Cutts, Felicity T. and Grenfell, Bryan T.},
  journal = {PLOS Medicine},
  volume  = {13},
  number  = {10},
  pages   = {e1002144},
  year    = {2016},
  doi     = {10.1371/journal.pmed.1002144}
}

@article{gastanaduy2018public,
  title   = {Public health responses during measles outbreaks in elimination settings: Strategies and challenges},
  author  = {Gasta{\~n}aduy, Paul A. and Banerjee, Emily and DeBolt, Chas and Bravo-Alc{\'a}ntara, Pamela and Samad, Samia A. and Pastor, Desiree and Rota, Paul A. and Patel, Manisha and Crowcroft, Natasha S. and Durrheim, David N.},
  journal = {Human Vaccines \& Immunotherapeutics},
  volume  = {14},
  number  = {9},
  pages   = {2222--2238},
  year    = {2018},
  doi     = {10.1080/21645515.2018.1474310}
}

@article{tao2018logistical,
  title   = {Logistical constraints lead to an intermediate optimum in outbreak response vaccination},
  author  = {Tao, Yun and Shea, Katriona and Ferrari, Matthew},
  journal = {PLOS Computational Biology},
  volume  = {14},
  number  = {5},
  pages   = {e1006161},
  year    = {2018},
  doi     = {10.1371/journal.pcbi.1006161}
}

@article{bonacic2012effectiveness,
  title   = {Effectiveness and timing of vaccination during school measles outbreak},
  author  = {Bona{\v{c}}i{\'c} Marinovi{\'c}, Axel Antonio and Swaan, Corien and Wichmann, Ole and van Steenbergen, Jim and Kretzschmar, Mirjam},
  journal = {Emerging Infectious Diseases},
  volume  = {18},
  number  = {9},
  pages   = {1405--1413},
  year    = {2012},
  doi     = {10.3201/eid1809.111578}
}

@misc{msf_outbreak_vaccination,
  author = {{M\'edecins Sans Fronti\`eres}},
  title  = {Choosing the outbreak response vaccination strategy},
  url    = {https://medicalguidelines.msf.org/en/viewport/mme/english/4-4-choosing-the-outbreak-response-vaccination-strategy-32407930.html},
  note   = {Accessed on 28 December 2026}
}

@article{do2025measles,
  title   = {Measles 2025},
  author  = {Do, Lien Anh Ha and Mulholland, Kim},
  journal = {New England Journal of Medicine},
  volume  = {393},
  number  = {24},
  pages   = {2447--2458},
  year    = {2025},
  doi     = {10.1056/NEJMra2504516}
}

@article{dong2025trends,
  title   = {Trends in County-Level {MMR} Vaccination Coverage in Children in the United States},
  author  = {Dong, Ensheng and Saiyed, Samee and Nearchou, Andreas and Okura, Yamato and Gardner, Lauren M.},
  journal = {JAMA},
  volume  = {334},
  number  = {8},
  pages   = {730--732},
  year    = {2025},
  doi     = {10.1001/jama.2025.8952}
}

@article{who2026progress,
  title   = {Progress toward measles elimination -- worldwide, 2000--2025},
  author  = {{World Health Organization}},
  journal = {Weekly Epidemiological Record},
  volume  = {101},
  number  = {47},
  year    = {2026},
  url     = {https://www.who.int/publications/journals/weekly-epidemiological-record/wer101-47}
}

@misc{cdc_mmr,
  author = {{Centers for Disease Control and Prevention}},
  title  = {Measles Vaccine Recommendations},
  url    = {https://www.cdc.gov/measles/hcp/vaccine-considerations/},
  note   = {Accessed on 28 December 2026}
}

@misc{cdc_measles_cases,
  author = {{Centers for Disease Control and Prevention}},
  title  = {Measles Cases and Outbreaks},
  year   = {2026},
  url    = {https://www.cdc.gov/measles/data-research/},
  note   = {Accessed on December 28, 2026}
}

@misc{texas2025outbreak,
  author = {{Texas Department of State Health Services}},
  title  = {Texas Announces End of West Texas Measles Outbreak},
  year   = {2025},
  month  = aug,
  url    = {https://www.dshs.texas.gov/news-alerts/texas-announces-end-west-texas-measles-outbreak}
}

@article{anderson1982directly,
  title   = {Directly transmitted infectious diseases: Control by vaccination},
  author  = {Anderson, Roy M. and May, Robert M.},
  journal = {Science},
  volume  = {215},
  number  = {4536},
  pages   = {1053--1060},
  year    = {1982},
  doi     = {10.1126/science.7063839}
}

@article{hethcote2000mathematics,
  title   = {The mathematics of infectious diseases},
  author  = {Hethcote, Herbert W.},
  journal = {SIAM Review},
  volume  = {42},
  number  = {4},
  pages   = {599--653},
  year    = {2000},
  doi     = {10.1137/S0036144500371907}
}

@article{glasser2016effect,
  title   = {The effect of heterogeneity in uptake of the measles, mumps, and rubella vaccine on the potential for outbreaks of measles: A modelling study},
  author  = {Glasser, John W. and Feng, Zhilan and Omer, Saad B. and Smith, Philip J. and Rodewald, Lance E.},
  journal = {The Lancet Infectious Diseases},
  volume  = {16},
  number  = {5},
  pages   = {599--605},
  year    = {2016},
  doi     = {10.1016/S1473-3099(16)00004-9}
}

@article{hao2019evaluating,
  title   = {Evaluating vaccination policies to accelerate measles elimination in {China}: A meta-population modelling study},
  author  = {Hao, Lixin and Glasser, John W. and Su, Qiru and Ma, Chao and Feng, Zhilan and Yin, Zundong and Goodson, James L. and Wen, Ning and Fan, Chunxiang and Yang, Hong and Rodewald, Lance E. and Feng, Zijian and Wang, Huaqing},
  journal = {International Journal of Epidemiology},
  volume  = {48},
  number  = {4},
  pages   = {1240--1251},
  year    = {2019},
  doi     = {10.1093/ije/dyz058}
}

@article{kiang2025modeling,
  title   = {Modeling reemergence of vaccine-eliminated infectious diseases under declining vaccination in the {US}},
  author  = {Kiang, Mathew V. and Bubar, Kate M. and Maldonado, Yvonne and Hotez, Peter J. and Lo, Nathan C.},
  journal = {JAMA},
  volume  = {333},
  number  = {24},
  pages   = {2176--2187},
  year    = {2025},
  doi     = {10.1001/jama.2025.6495}
}

@article{oveson2026projected,
  title   = {Projected effects of removing school-entry vaccination requirements on measles transmission in {Florida}},
  author  = {Oveson, Alice and Gumel, Abba B.},
  journal = {Proceedings of the National Academy of Sciences},
  volume  = {123},
  number  = {40},
  pages   = {e2610455123},
  year    = {2026},
  doi     = {10.1073/pnas.2610455123}
}

@article{chukwu2026forecasting,
  title   = {Forecasting and quantifying the role of vaccination strategies in the 2025 {Texas} measles outbreak: A modeling and time series analysis approach},
  author  = {Chukwu, Chidozie W.},
  journal = {BMC Infectious Diseases},
  volume  = {26},
  number  = {1},
  pages   = {530},
  year    = {2026},
  doi     = {10.1186/s12879-026-12720-0}
}

@article{bacaer2014probability,
  title   = {On the probability of extinction in a periodic environment},
  author  = {Baca{\"e}r, Nicolas and Ait Dads, El Hadi},
  journal = {Journal of Mathematical Biology},
  volume  = {68},
  number  = {3},
  pages   = {533--548},
  year    = {2014},
  doi     = {10.1007/s00285-012-0623-9}
}

@article{earn2000simple,
  title   = {A simple model for complex dynamical transitions in epidemics},
  author  = {Earn, David J. D. and Rohani, Pejman and Bolker, Benjamin M. and Grenfell, Bryan T.},
  journal = {Science},
  volume  = {287},
  number  = {5453},
  pages   = {667--670},
  year    = {2000},
  doi     = {10.1126/science.287.5453.667}
}

@article{dalziel2016persistent,
  title   = {Persistent chaos of measles epidemics in the prevaccination {United States} caused by a small change in seasonal transmission patterns},
  author  = {Dalziel, Benjamin D. and Bj{\o}rnstad, Ottar N. and van Panhuis, Willem G. and Burke, Donald S. and Metcalf, C. Jessica E. and Grenfell, Bryan T.},
  journal = {PLOS Computational Biology},
  volume  = {12},
  number  = {2},
  pages   = {e1004655},
  year    = {2016},
  doi     = {10.1371/journal.pcbi.1004655}
}

@article{grais2008time,
  title   = {Time is of the essence: Exploring a measles outbreak response vaccination in {Niamey}, {Niger}},
  author  = {Grais, R. F. and Conlan, A. J. K. and Ferrari, M. J. and Djibo, A. and Le Menach, A. and Bj{\o}rnstad, O. N. and Grenfell, B. T.},
  journal = {Journal of the Royal Society Interface},
  volume  = {5},
  number  = {18},
  pages   = {67--74},
  year    = {2008},
  doi     = {10.1098/rsif.2007.1038}
}

@article{oraby2026measles,
  title   = {The 2025 measles outbreak in {Texas}},
  author  = {Oraby, Tamer and Ndeffo-Mbah, Martial L.},
  journal = {BMC Infectious Diseases},
  volume  = {26},
  pages   = {1430},
  year    = {2026},
  doi     = {10.1186/s12879-026-13663-2}
}

@article{hridoy2026stochastic,
  title={A stochastic dose-response framework for environmentally persistent pathogens},
  author={Hridoy, Mahmudul Bari and Hartmann, Arik and Langwig, Kate E and Hoyt, Joseph R and Childs, Lauren M},
  journal={arXiv preprint arXiv:2608.19607},
  year={2026}
}

@article{kaye2022direct,
  title={A direct comparison of methods for assessing the threat from emerging infectious diseases in seasonally varying environments},
  author={Kaye, Alexander R. and Hart, William S. and Bromiley, J. and Iwami, Shingo and Thompson, Robin N.},
  journal={Journal of Theoretical Biology},
  volume={548},
  pages={111195},
  year={2022},
  doi={10.1016/j.jtbi.2022.111195}
}

@article{kaye2025quantifying,
  title={Quantifying infectious disease epidemic risks: A practical approach for seasonal pathogens},
  author={Kaye, Alexander R. and Guzzetta, Giorgio and Tildesley, Michael J. and Thompson, Robin N.},
  journal={PLOS Computational Biology},
  volume={21},
  number={2},
  pages={e1012364},
  year={2025},
  doi={10.1371/journal.pcbi.1012364}
}

@article{wellham2026systematic,
  title={A systematic review to guide measles exposure periods for contact tracing},
  author={Wellham, Haley F and Gillani, Sarah and Ameaka, Fatima Nkempu and Campbell, Elizabeth A and Toner, Eric S and Ravi, Sanjana and Soneja, Sutyajeet and Rivers, Caitlin M},
  journal={EBioMedicine},
  volume={124},
  pages={106138},
  year={2026},
  doi={10.1016/j.ebiom.2026.106138}
}

\clearpage

%\appendix
%%%%%%%%%%%%%%%%%%%%%%%%%%%%%%%%%%%%%%%%%%%%%%%%%%%%
% SUPPLEMENTARY INFORMATION
%%%%%%%%%%%%%%%%%%%%%%%%%%%%%%%%%%%%%%%%%%%%%%%%%%%%

%--------------------------------------------------
% Supplementary numbering
%--------------------------------------------------

\setcounter{section}{0}
\renewcommand{\thesection}{S\arabic{section}}

\setcounter{subsection}{0}

\setcounter{equation}{0}
\renewcommand{\theequation}{\thesection.\arabic{equation}}

\setcounter{figure}{0}
\renewcommand{\thefigure}{S\arabic{figure}}

\setcounter{table}{0}
\renewcommand{\thetable}{S\arabic{table}}

%%%%%%%%%%%%%%%%%%%%%%%%%%%%%%%%%%%%%%%%%%%%%%%%%%%%
\section{Derivation of the branching-process approximation}
\label{app:BPA}
%%%%%%%%%%%%%%%%%%%%%%%%%%%%%%%%%%%%%%%%%%%%%%%%%%%%

To derive the BPA, we linearize the system in Eq.~\eqref{eq:measles_model} about the disease-free trajectory associated with vaccination strategy $u$. Given the slow demographic turnover relative to the time scale of infection, we neglect recruitment and mortality in the uninfected compartments. The disease-free trajectory is given by
\begin{equation}
\begin{aligned}
\dot S_u &= -\nu_1(t)S_u,\\
\dot V_{1,u} &= \nu_1(t)S_u-\nu_2(t)V_{1,e,u},\\
\dot V_{2,u} &= \nu_2(t)V_{1,e,u},
\end{aligned}
\label{eq:BPA_DFtrajectory}
\end{equation}
with $R_u$ constant. For each campaign starting at $t_k=k\omega+\tau$, the eligible population satisfies
\begin{equation}
\dot V_{1,e,u}=-\nu_2(t)V_{1,e,u},\qquad V_{1,e,u}(t_k)=V_{1,u}(t_k),
\label{eq:BPA_eligible}
\end{equation}
for $t_k\leq t<t_k+d_v$, with $V_{1,e,u}=0$ outside the vaccination campaigns. Along this trajectory, the rate at which one infectious individual generates new exposed individuals is
\begin{equation}
\lambda_u(t)=\beta(t)\frac{S_u(t)+(1-\varepsilon_1)V_{1,u}(t)+(1-\varepsilon_2)V_{2,u}(t)}{N_0}.
\label{eq:BPA_lambda_appendix}
\end{equation}

Under this linearization, only the events that change $(E,I)$ contribute to the BPA (Table~\ref{tab:BPA_transitions}). For simplicity, we use $(E,I)$ to denote the exposed and infectious stages of the branching process. Let
\begin{equation}
D_I=\gamma+\mu+\delta
\label{eq:BPA_DI}
\end{equation}
denote the total removal rate of infectious individuals.

\begin{table}[H]
\centering
\caption{Transitions and rates for the branching-process approximation.}
\label{tab:BPA_transitions}
\small
\begin{tabular}{clll}
\toprule
\textbf{Event} & \textbf{Event description} & \textbf{State transition} & \textbf{Rate}\\
\midrule
1 & Progression to infectious class & $(E,I)\to(E-1,I+1)$ & $\sigma E$\\
2 & Natural death of exposed individual & $(E,I)\to(E-1,I)$ & $\mu E$\\
3 & Production of a new exposed individual & $(E,I)\to(E+1,I)$ & $\lambda_u(t)I$\\
4 & Removal of infectious individual & $(E,I)\to(E,I-1)$ & $D_I I$\\
\bottomrule
\end{tabular}
\end{table}

%%%%%%%%%%%%%%%%%%%%%%%%%%%%%%%%%%%%%%%%%%%%%%%%%%%%
\subsection{Forward Kolmogorov differential equations}
%%%%%%%%%%%%%%%%%%%%%%%%%%%%%%%%%%%%%%%%%%%%%%%%%%%%

To compute the outbreak probability in Eq.~\eqref{eq:BPA_threshold}, we consider the branching process stopped upon reaching the outbreak threshold $m$. There are $m(m+1)/2$ ordered pairs $(e,i)$ satisfying $e+i<m$, together with an additional absorbing state corresponding to reaching the outbreak threshold. For numerical computation, the FKDEs in Eqs.~\eqref{eq:BPA_forward} and \eqref{eq:BPA_forward_threshold} are written in matrix form as
\begin{equation}
\frac{d\mathbf p(t)}{dt}=[A_0+\lambda_u(t)A_1]\mathbf p(t),
\label{eq:BPA_forward_matrix}
\end{equation}
where $\mathbf p(t)$ is the column vector of state probabilities and $A_0$ and $A_1$ are constant matrices of dimension $[m(m+1)/2+1]\times[m(m+1)/2+1]$. The matrix $A_0$ is associated with events 1, 2, and 4, while $A_1$ is associated with event 3 in Table~\ref{tab:BPA_transitions}. Infection events from states with $e+i=m-1$ lead to the additional absorbing state. Both matrices have nonnegative off-diagonal entries and zero column sums.

For an introduction of $e_0$ exposed and $i_0$ infectious individuals at time $t_0$, with $e_0+i_0<m$, we solve Eq.~\eqref{eq:BPA_forward_matrix} with $p_{e_0,i_0}(t_0)=1$ and all other probabilities initially zero. The outbreak probability is obtained as
\begin{equation}
P_{\mathrm{out},u}^{(m)}(t_0;T)\approx p_m(t_0+T),
\end{equation}
where $p_m(t)$ is the probability accumulated in the additional absorbing state.

%%%%%%%%%%%%%%%%%%%%%%%%%%%%%%%%%%%%%%%%%%%%%%%%%%%%
\subsection{Backward Kolmogorov differential equations}
%%%%%%%%%%%%%%%%%%%%%%%%%%%%%%%%%%%%%%%%%%%%%%%%%%%%

For the study of extinction probabilities, we consider the branching process without the outbreak threshold. Let
\begin{equation}
P_{(e,i),(e',i')}(t_0,t)=\mathbb P\left((E(t),I(t))=(e',i')\,\big|\,(E(t_0),I(t_0))=(e,i)\right)
\label{eq:BPA_transition_probability}
\end{equation}
denote the transition probability for the BPA. The initial states for a single introduction are $(E,I)=(1,0)$ or $(0,1)$, and the absorbing state is $(E,I)=(0,0)$. The initial population composition of the disease-free trajectory and the vaccination schedule are fixed when varying $t_0$.

The time interval $[t_0,t]$ is partitioned into a short increment $[t_0,t_0+\Delta t_0]$ and the remaining interval $[t_0+\Delta t_0,t]$. From the transitions in Table~\ref{tab:BPA_transitions}, we obtain
\begin{equation}
\begin{aligned}
P_{(e,i),(e',i')}(t_0,t)
={}&\underbrace{\sigma e\,\Delta t_0}_{(e,i)\to(e-1,i+1)}
P_{(e-1,i+1),(e',i')}(t_0+\Delta t_0,t)\\[2mm]
&+\underbrace{\mu e\,\Delta t_0}_{e\to e-1}
P_{(e-1,i),(e',i')}(t_0+\Delta t_0,t)\\[2mm]
&+\underbrace{\lambda_u(t_0)i\,\Delta t_0}_{e\to e+1}
P_{(e+1,i),(e',i')}(t_0+\Delta t_0,t)\\[2mm]
&+\underbrace{D_I i\,\Delta t_0}_{i\to i-1}
P_{(e,i-1),(e',i')}(t_0+\Delta t_0,t)\\[2mm]
&+\underbrace{\bigl[1-\mathcal N(t_0)\Delta t_0\bigr]}_{\text{no change}}
P_{(e,i),(e',i')}(t_0+\Delta t_0,t)+o(\Delta t_0),
\end{aligned}
\label{eq:BPA_first_step}
\end{equation}
where the total event rate is
\begin{equation}
\mathcal N(t_0)=(\sigma+\mu)e+[\lambda_u(t_0)+D_I]i.
\label{eq:BPA_total_rate}
\end{equation}

Subtracting $P_{(e,i),(e',i')}(t_0+\Delta t_0,t)$ from both sides, dividing by $\Delta t_0$, and letting $\Delta t_0\to0^+$ yields the backward Kolmogorov differential equation (BKDE):
\begin{equation}
\begin{aligned}
-\frac{\partial P_{(e,i),(e',i')}}{\partial t_0}
={}&\sigma e\,P_{(e-1,i+1),(e',i')}
+\mu e\,P_{(e-1,i),(e',i')}\\
&+\lambda_u(t_0)i\,P_{(e+1,i),(e',i')}
+D_I i\,P_{(e,i-1),(e',i')}\\
&-\mathcal N(t_0)P_{(e,i),(e',i')},
\end{aligned}
\label{eq:BPA_BKDE_general}
\end{equation}
where all probabilities are evaluated at $(t_0,t)$ and terms with zero transition rates are omitted.

Let
\begin{equation}
q_E(t_0,t):=P_{(1,0),(0,0)}(t_0,t),\qquad
q_I(t_0,t):=P_{(0,1),(0,0)}(t_0,t)
\label{eq:BPA_finite_ext}
\end{equation}
denote the probabilities that the infection is extinct by time $t$ following introduction at time $t_0$ of one exposed or one infectious individual, respectively. By the branching property,
\begin{equation}
P_{(e,i),(0,0)}(t_0,t)=q_E(t_0,t)^e q_I(t_0,t)^i,\qquad
P_{(0,0),(0,0)}(t_0,t)=1.
\label{eq:BPA_branching_property}
\end{equation}
Applying the branching property to Eq.~\eqref{eq:BPA_BKDE_general} yields two coupled BKDEs:
\begin{align}
-\frac{\partial q_E}{\partial t_0}
&=\sigma q_I+\mu-(\sigma+\mu)q_E,
\label{eq:BPA_qE}\\[2mm]
-\frac{\partial q_I}{\partial t_0}
&=\lambda_u(t_0)q_Eq_I+D_I-[\lambda_u(t_0)+D_I]q_I,
\label{eq:BPA_qI}
\end{align}
with terminal conditions $q_E(t,t)=q_I(t,t)=0$.

Equivalently, the BKDEs can be written in the general form
\begin{equation}
-\frac{\partial q_j(t_0,t)}{\partial t_0}
=h_j(t_0)\bigl[g_j(t_0,q_E,q_I)-q_j(t_0,t)\bigr],\qquad j\in\{E,I\},
\label{eq:BPA_general}
\end{equation}
where the probability generating functions associated with the exposed and infectious stages are
\begin{equation}
g_E(q_I)=\frac{\sigma q_I+\mu}{\sigma+\mu},
\label{eq:BPA_pgfE}
\end{equation}
and
\begin{equation}
g_I(t_0,q_E,q_I)=\frac{\lambda_u(t_0)q_Eq_I+D_I}{\lambda_u(t_0)+D_I},
\label{eq:BPA_pgfI}
\end{equation}
respectively, with
\[
h_E=\sigma+\mu,\qquad h_I(t_0)=\lambda_u(t_0)+D_I.
\]

The asymptotic extinction probabilities
\begin{equation}
Q_E(t_0)=\lim_{t\to\infty}q_E(t_0,t),\qquad Q_I(t_0)=\lim_{t\to\infty}q_I(t_0,t)
\label{eq:BPA_Q_def}
\end{equation}
satisfy
\begin{align}
-\frac{dQ_E(t_0)}{dt_0}
&=\sigma Q_I(t_0)+\mu-(\sigma+\mu)Q_E(t_0),
\label{eq:BPA_QE}\\[2mm]
-\frac{dQ_I(t_0)}{dt_0}
&=\lambda_u(t_0)Q_E(t_0)Q_I(t_0)+D_I\nonumber\\
&\qquad-[\lambda_u(t_0)+D_I]Q_I(t_0).
\label{eq:BPA_QI}
\end{align}
Since $q_u$ is constant after the final vaccination campaign, $\lambda_u$ is then $\omega$-periodic, and so are $Q_E$ and $Q_I$~\cite{hridoy2025investigating}. The asymptotic extinction probabilities can be obtained by solving Eqs.~\eqref{eq:BPA_qE} and \eqref{eq:BPA_qI} backward from zero terminal conditions over successive periods until convergence. For earlier introduction times, the backward integration is continued using the prescribed vaccination schedule.

The corresponding probabilities of non-extinction are
\begin{equation}
\mathbb P_{\mathrm{out}}^{E}(t_0)=1-Q_E(t_0),\qquad \mathbb P_{\mathrm{out}}^{I}(t_0)=1-Q_I(t_0),
\label{eq:BPA_Pout}
\end{equation}
and, by the branching property, an introduction of $e_0$ exposed and $i_0$ infectious individuals goes extinct with probability $Q_E(t_0)^{e_0}Q_I(t_0)^{i_0}$. These asymptotic probabilities are distinct from the finite-time outbreak probabilities considered in Section~\ref{sec:outcomes}.

%%%%%%%%%%%%%%%%%%%%%%%%%%%%%%%%%%%%%%%%%%%%%%%%%%%%
\section{Outcome measures}\label{app:outcomes}
%%%%%%%%%%%%%%%%%%%%%%%%%%%%%%%%%%%%%%%%%%%%%%%%%%%%

\begin{enumerate}[(i)]

\item \label{item:SI_out_R} Reproduction numbers:

To derive $\mathcal R_0$, we linearize the system in Eq.~\eqref{eq:measles_model} about the fully susceptible disease-free equilibrium in the absence of vaccination. Using the next-generation matrix approach, for a constant transmission rate $\beta$, the infection and transition matrices are given by
\begin{equation}
F=
\begin{pmatrix}
0 & \beta\\
0 & 0
\end{pmatrix},
\qquad
\mathcal V=
\begin{pmatrix}
\sigma+\mu & 0\\
-\sigma & D_I
\end{pmatrix},
\end{equation}
where $D_I=\gamma+\mu+\delta$. The next-generation matrix is
\begin{equation}
F\mathcal V^{-1}=
\begin{pmatrix}
\dfrac{\beta\sigma}{(\sigma+\mu)D_I} &
\dfrac{\beta}{D_I}\\[3mm]
0 & 0
\end{pmatrix}.
\end{equation}
Thus,
\begin{equation}
\mathcal R_0=\rho(F\mathcal V^{-1})
=\frac{\beta\sigma}{(\sigma+\mu)(\gamma+\mu+\delta)}.
\end{equation}
The corresponding instantaneous reproduction numbers for time-dependent transmission are given in Eq.~\eqref{eq:R0t}.

\item \label{item:SI_out_mean} Mean equations for the BPA:

Let $\bar E_u(t)$ and $\bar I_u(t)$ denote the expected numbers of exposed and infectious individuals in the branching process under vaccination strategy $u$. From the transitions in Table~\ref{tab:BPA_transitions}, we obtain
\begin{equation}
\begin{aligned}
\dot{\bar E}_u &= \lambda_u(t)\bar I_u-(\sigma+\mu)\bar E_u,\\
\dot{\bar I}_u &= \sigma\bar E_u-D_I\bar I_u,
\end{aligned}
\label{eq:BPA_mean}
\end{equation}
with initial conditions $(\bar E_u(t_0),\bar I_u(t_0))=(e_0,i_0)$. The expected cumulative number of symptom onsets following introduction at $t_0$ is given by
\begin{equation}
\bar C_u(t)=\int_{t_0}^{t}\sigma\bar E_u(s)\,ds.
\label{eq:BPA_mean_onsets}
\end{equation}

\item \label{item:SI_out_risk} CTMC estimates of outbreak probability:

For each introduction time $t_0$ and vaccination strategy $u$, we generate $n$ independent realizations of the CTMC using the tau-leaping method. Let $k_u(t_0)$ denote the number of realizations reaching the outbreak threshold $m$ within time $T$. The CTMC estimate of the outbreak probability is
\begin{equation}
\widehat P_{\mathrm{out},u}^{(m)}(t_0;T)=\frac{k_u(t_0)}{n}.
\label{eq:CTMC_outbreak_probability}
\end{equation}
Using the Wilson score method~\cite{wilson1927probable}, the two-sided 95\% confidence interval is given by
\begin{equation}
\widehat p^{\,\pm}=
\frac{
\widehat p+\dfrac{z^2}{2n}
\pm z\sqrt{\dfrac{\widehat p(1-\widehat p)}{n}
+\dfrac{z^2}{4n^2}}
}{
1+\dfrac{z^2}{n}
},
\label{eq:Wilson_CI}
\end{equation}
where $\widehat p=\widehat P_{\mathrm{out},u}^{(m)}(t_0;T)$ and $z=1.96$.

\end{enumerate}

%%%%%%%%%%%%%%%%%%%%%%%%%%%%%%%%%%%%%%%%%%%%%%%%%%%%
\section{Model parameters and calibration}\label{app:calibration}
%%%%%%%%%%%%%%%%%%%%%%%%%%%%%%%%%%%%%%%%%%%%%%%%%%%%

\subsection{Data and initial conditions}\label{app:data}

Daily counts were extracted from the epidemic curve on page 15 of the DSHS update~\cite{TexasDSHSMeaslesUpdate2025}. Dates without bars within the plotted interval were assigned zero counts. The resulting series contains 40 zero-count days, with the last nonzero count occurring on July 1. Dates beyond the plotted interval were excluded from the calibration likelihood.

Initial compartment fractions were constructed using the 2024 age-specific population estimates for the 37 affected counties. Infants younger than one year were allocated to $S$. For children aged 1--4 years, we used the statewide MMR coverage estimate of 92.8\% by age 24 months for the 2020--2021 birth cohorts, allocating the vaccinated fraction to $V_1$. For children aged 5--11 and 12--17 years, county-level kindergarten and seventh-grade MMR coverage were used, respectively, with vaccinated individuals allocated to $V_2$. The remaining children were allocated to $S$.

For adults, let $h$ denote the assumed effective protection and $z$ the fraction of protection attributed to prior infection. The adult compartment fractions are given by
\begin{equation}
\begin{aligned}
p_R^{(A)} &= zh, \qquad p_{V_2}^{(A)}=\frac{(1-z)h}{\varepsilon_2},\\
p_{V_1}^{(A)} &= 0, \qquad p_S^{(A)}=1-p_R^{(A)}-p_{V_2}^{(A)}.
\end{aligned}
\label{eq:adult_compartment_fractions}
\end{equation}
Using $h=0.95$ and $z=0.5$, and aggregating across counties and age groups according to their population sizes, we obtain
\begin{equation}
(p_S,p_{V_1},p_{V_2},p_R)\approx(0.050051,0.045423,0.543607,0.360918).
\label{eq:initial_compartment_fractions}
\end{equation}
The corresponding effective susceptible fraction before allocating initial infections is $q_{\mathrm{pre}}=p_S+(1-\varepsilon_1)p_{V_1}+(1-\varepsilon_2)p_{V_2}\approx0.069539$. For each parameter draw, the initial conditions are obtained as
\begin{equation}
\begin{aligned}
E_0 &= B_0f_E,\qquad I_0=B_0(1-f_E),\\
(S_0,V_{1,0},V_{2,0},R(0)) &= (N_0-B_0)(p_S,p_{V_1},p_{V_2},p_R),
\end{aligned}
\label{eq:calibration_initial_conditions}
\end{equation}
giving the initial effective susceptible fraction
\begin{equation}
q_0=\left(1-\frac{B_0}{N_0}\right)q_{\mathrm{pre}}.
\label{eq:initial_susceptibility}
\end{equation}

The model distinguishes first-dose administration,
$\nu_1(t)S(t)$, from second-dose administration,
$\nu_2(t)V_{1,e}(t)$.

We examined monthly pediatric measles-containing
vaccine administration records from the Texas
Immunization Registry (ImmTrac2) for the 37 study
counties \cite{TexasDSHSImmTrac2Administration}.
The published numeric entries for February through
June 2025, the five complete calendar months within
the calibration window, summed to $60{,}399$ doses.

These records do not distinguish dose order or
provide individual administration dates.
Furthermore, they exclude adult vaccinations and
contain suppressed and missing observations.

Under the assumed vaccine efficacies, administering
a first dose reduces the effective susceptible count
by $\varepsilon_1=0.93$, whereas administering a second
dose reduces it by
$\varepsilon_2-\varepsilon_1=0.04$.
Consequently, aggregate vaccination counts do not
uniquely determine the corresponding changes in
effective susceptibility.

We therefore specified no explicit vaccination
schedule during the reference calibration, setting
$\nu_1(t)=\nu_2(t)=0$ for $0\leq t<T_c$.
The auxiliary eligibility variable $V_{1,e}$ was
set to zero outside modeled vaccination campaigns.

This assumption does not imply that vaccination
ceased during the outbreak or that its effects
were negligible.

To obtain the disease-induced mortality rate from a specified probability of disease-induced death, $p_D$, we account for the competing exits from the infectious compartment:
\begin{equation}
p_D=\frac{\delta}{\gamma+\mu+\delta}
\quad\Longrightarrow\quad
\delta=\frac{p_D(\gamma+\mu)}{1-p_D}.
\label{eq:disease_mortality_rate}
\end{equation}
The value of $\delta$ in Table~\ref{tab:param_values} corresponds to approximately 2.62 disease-induced deaths per 1,000 individuals entering the infectious compartment.

%%%%%%%%%%%%%%%%%%%%%%%%%%%%%%%%%%%%%%%%%%%%%%%%%%%%
\subsection{Bayesian parameter estimation}\label{app:estimation}
%%%%%%%%%%%%%%%%%%%%%%%%%%%%%%%%%%%%%%%%%%%%%%%%%%%%

Using the parameterization in Section~\ref{sec:estimation} and the initial effective susceptible fraction in Eq.~\eqref{eq:initial_susceptibility}, the transmission parameters are recovered for each posterior draw as
\begin{equation}
\beta(0)=\frac{\alpha_0}{q_0},\qquad
\bar\beta=\frac{\alpha_0}{q_0[1+a\cos(2\pi t_p/\omega)]}.
\label{eq:derived_transmission}
\end{equation}
For simulations beyond the calibration window, we obtain $\beta_b=\bar\beta(1-a)$ for each posterior draw, as described in Section~\ref{sec:estimation}.

Under the negative-binomial observation model, the posterior distribution is given by
\begin{equation}
\pi(\boldsymbol{\theta}\mid\mathbf y)\propto\pi(\boldsymbol{\theta})
\prod_{d=0}^{T_c-1}
\frac{\Gamma(y_d+k_{\mathrm{day}})}
{\Gamma(k_{\mathrm{day}})\Gamma(y_d+1)}
\left(\frac{k_{\mathrm{day}}}{k_{\mathrm{day}}+m_d}\right)^{k_{\mathrm{day}}}
\left(\frac{m_d}{k_{\mathrm{day}}+m_d}\right)^{y_d},
\label{eq:posterior_distribution}
\end{equation}
where $\mathbf y=(y_0,\ldots,y_{T_c-1})$ denotes the observed daily case counts, $\pi(\boldsymbol{\theta})$ is the joint prior density, and $m_d=m_d(\boldsymbol{\theta})$ is given in Eq.~\eqref{eq:daily_expected_counts}. The priors are specified independently (Table~\ref{tab:priors}), subject to $0<B_0<N_0$.

\begin{table}[H]
\centering
\caption{Prior distributions for the estimated parameters. The Gamma distribution is parameterized by shape and scale.}
\label{tab:priors}
\footnotesize
\renewcommand{\arraystretch}{1}
\setlength{\tabcolsep}{6pt}
\begin{tabular}{c c}
\toprule
\textbf{Parameter} & \textbf{Prior distribution}\\
\midrule
$\alpha_0$ & $\log\alpha_0\sim\mathcal N(\log 0.25,1)$\\
$a$ & $\operatorname{Beta}(2,2)$\\
$t_p$ & $\mathcal U(0,365)$\\
$B_0$ & $\operatorname{Gamma}(2,20)$\\
$f_E$ & $\mathcal U(0,1)$\\
$k_{\mathrm{day}}$ & $\log k_{\mathrm{day}}\sim\mathcal N(\log 10,1.5^2)$\\
\bottomrule
\end{tabular}
\end{table}

Posterior sampling was performed using the DEMetropolisZ sampler in PyMC (version 5.25.1), with four chains of 4,000 tuning iterations and 10,000 retained draws each. The deterministic model was integrated using the DOP853 solver with relative and absolute tolerances of $10^{-8}$ and $10^{-9}$, respectively, and a maximum step size of one day.

%%%%%%%%%%%%%%%%%%%%%%%%%%%%%%%%%%%%%%%%%%%%%%%%%%%%
\subsection{Calibration diagnostics and sensitivity analyses}\label{app:diagnostics}
%%%%%%%%%%%%%%%%%%%%%%%%%%%%%%%%%%%%%%%%%%%%%%%%%%%%

Sampling performance was assessed using rank-normalized $\widehat R$ and bulk and tail effective sample sizes (ESS), computed using ArviZ (version 0.23.4). Across the reference and alternative fits, the maximum $\widehat R$ was below 1.01, and the minimum bulk and tail ESS exceeded 1,100 and 1,300, respectively. Diagnostics were also examined for the sine and cosine transformations of the peak phase $t_p$.

Numerical accuracy was assessed at 40 posterior draws by tightening the relative and absolute solver tolerances to $10^{-11}$ and $10^{-12}$, respectively, with a maximum step size of 0.25 days. The maximum absolute changes in log-likelihood and expected daily counts were $4.01\times10^{-10}$ and $1.28\times10^{-10}$, respectively.

Posterior predictive checks were performed using 1,000 joint posterior draws, generating replicated daily counts from the negative-binomial observation model. Selected summaries are given in Table~\ref{tab:posterior_predictive}. These checks assess agreement with the calibration data rather than independent predictive performance.

\begin{table}[H]
\centering
\caption{Posterior predictive checks for selected features of the observed outbreak. PI denotes the prediction interval.}
\label{tab:posterior_predictive}
\footnotesize
\renewcommand{\arraystretch}{1}
\setlength{\tabcolsep}{6pt}
\begin{tabular}{l c c c}
\toprule
\textbf{Quantity} & \textbf{Observed} & \textbf{Predictive median} & \textbf{95\% PI}\\
\midrule
Cases during first 14 days & 35 & 37 & $[22,55]$\\
Cases during last 14 days & 6 & 5 & $[1,12]$\\
Maximum daily count & 17 & 20 & $[16,28]$\\
Number of zero-count days & 40 & 35 & $[25,45]$\\
\bottomrule
\end{tabular}
\end{table}

Sensitivity analyses were performed by replacing the reference prior on $a$ with $\mathcal U(0,1)$ and reducing assumed adult protection to $h=0.90$, separately. The remaining priors and model assumptions were unchanged. Selected posterior estimates are given in Table~\ref{tab:calibration_sensitivity}, with the reference estimates provided in Table~\ref{tab:param_values}.

\begin{table}[H]
\centering
\caption{Posterior medians and equal-tailed 95\% credible intervals under alternative calibration assumptions.}
\label{tab:calibration_sensitivity}
\footnotesize
\renewcommand{\arraystretch}{1}
\setlength{\tabcolsep}{6pt}
\begin{tabular}{c c c}
\toprule
\textbf{Parameter} & \textbf{Uniform prior for $a$} & \textbf{90\% adult protection}\\
\midrule
$\alpha_0$ & $0.329\ [0.277,0.382]$ & $0.326\ [0.277,0.381]$\\
$a$ & $0.879\ [0.826,0.920]$ & $0.873\ [0.820,0.914]$\\
$t_p$ & $293.6\ [286.6,304.3]$ & $293.8\ [286.7,303.7]$\\
$B_0$ & $25.07\ [16.73,35.79]$ & $25.63\ [17.11,36.97]$\\
$\beta(0)$ & $4.73\ [3.98,5.49]$ & $3.03\ [2.58,3.55]$\\
$\bar\beta$ & $3.65\ [2.83,4.50]$ & $2.34\ [1.85,2.90]$\\
\bottomrule
\end{tabular}
\end{table}

The deterministic trajectories in Fig.~\ref{fig:calibration} were obtained using 2,000 joint posterior draws. The CTMC sample paths were generated by event-driven thinning conditional on a representative joint posterior draw, with initial compartment sizes rounded to integers while preserving the total population.

%%%%%%%%%%%%%%%%%%%%%%%%%%%%%%%%%%%%%%%%%%%%%%%%%%%%
\section{Global sensitivity analysis}\label{app:gsa}
%%%%%%%%%%%%%%%%%%%%%%%%%%%%%%%%%%%%%%%%%%%%%%%%%%%%

The eleven parameters considered in the global sensitivity analysis are sampled independently from uniform distributions over the ranges given in Table~\ref{tab:gsa_ranges}. The ranges for $\bar{\beta}$, $a$, $t_p$, $B_0$, and $f_E$ correspond to their marginal 95\% posterior credible intervals, while the remaining ranges are prescribed. All other parameters are fixed at their reference values.

\begin{table}[htbp]
\centering
\caption{\textbf{Parameter ranges used in the global sensitivity analysis.}}
\label{tab:gsa_ranges}
\footnotesize
\begin{tabular}{lll}
\toprule
\textbf{Parameter} & \textbf{Sampling range} & \textbf{Basis} \\
\midrule
$\bar{\beta}$ & $[2.823,4.425]$ & 95\% CrI \\
$a$ & $[0.821,0.916]$ & 95\% CrI \\
$t_p$ & $[286.77,303.78]$ & 95\% CrI \\
$B_0$ & $[17.1,37.2]$ & 95\% CrI \\
$f_E$ & $[0.054,0.943]$ & 95\% CrI \\
$\sigma$ & $[1/12,1/9]$ & Prescribed \\
$\gamma$ & $[1/9,1/7]$ & Prescribed \\
$\varepsilon_1$ & $[0.90,0.96]$ & Prescribed \\
$\tau_r$ & $[0,21]$ & Prescribed \\
$d_v$ & $[7,21]$ & Prescribed \\
$f_S$ & $[0.10,0.50]$ & Prescribed \\
\bottomrule
\end{tabular}
\end{table}

Using a scrambled Sobol sequence, we construct two sample matrices $A$ and $B$ of dimension $N_s\times d$, where $N_s$ is the base sample size and $d=11$ is the number of sampled parameters. Let $A_B^{(i)}$ denote the matrix obtained by replacing the $i$th column of $A$ with the corresponding column of $B$. The sensitivity indices in Eq.~\eqref{eq:sobol_indices} are computed using the Jansen estimators~\cite{jansen1999analysis},
\begin{equation}
\begin{aligned}
\widehat{S}_i&=1-\frac{1}{2N_s\widehat{V}}\sum_{j=1}^{N_s}
\left(Y_B^{(j)}-Y_{A_B^{(i)}}^{(j)}\right)^2,\\
\widehat{S}_{T_i}&=\frac{1}{2N_s\widehat{V}}\sum_{j=1}^{N_s}
\left(Y_A^{(j)}-Y_{A_B^{(i)}}^{(j)}\right)^2,
\end{aligned}
\label{eq:jansen_estimators}
\end{equation}
where $Y_A^{(j)}$, $Y_B^{(j)}$, and $Y_{A_B^{(i)}}^{(j)}$ denote the outcomes obtained from the $j$th rows of the corresponding sample matrices, and
\begin{equation}
\widehat{V}=\frac{1}{2N_s}\sum_{j=1}^{N_s}
\left(Y_A^{(j)}-Y_B^{(j)}\right)^2.
\label{eq:gsa_variance}
\end{equation}

For each parameter combination, $\Delta_P$ and $\Delta_C$ are obtained using the BPA and the deterministic model, respectively, with the reference and vaccination scenarios evaluated under identical epidemiological conditions. The sampling scheme requires $N_s(d+2)$ parameter evaluations. Numerical convergence of the sensitivity estimates is assessed with increasing base sample size.

%%%%%%%%%%%%%%%%%%%%%%%%%%%%%%%%%%%%%%%%%%%%%%%%%%%%
\section{Sensitivity analysis of outbreak prevention and mitigation}
\label{app:robustness}
\begin{figure}[htbp]
    \centering
    \includegraphics[width=0.95\textwidth]{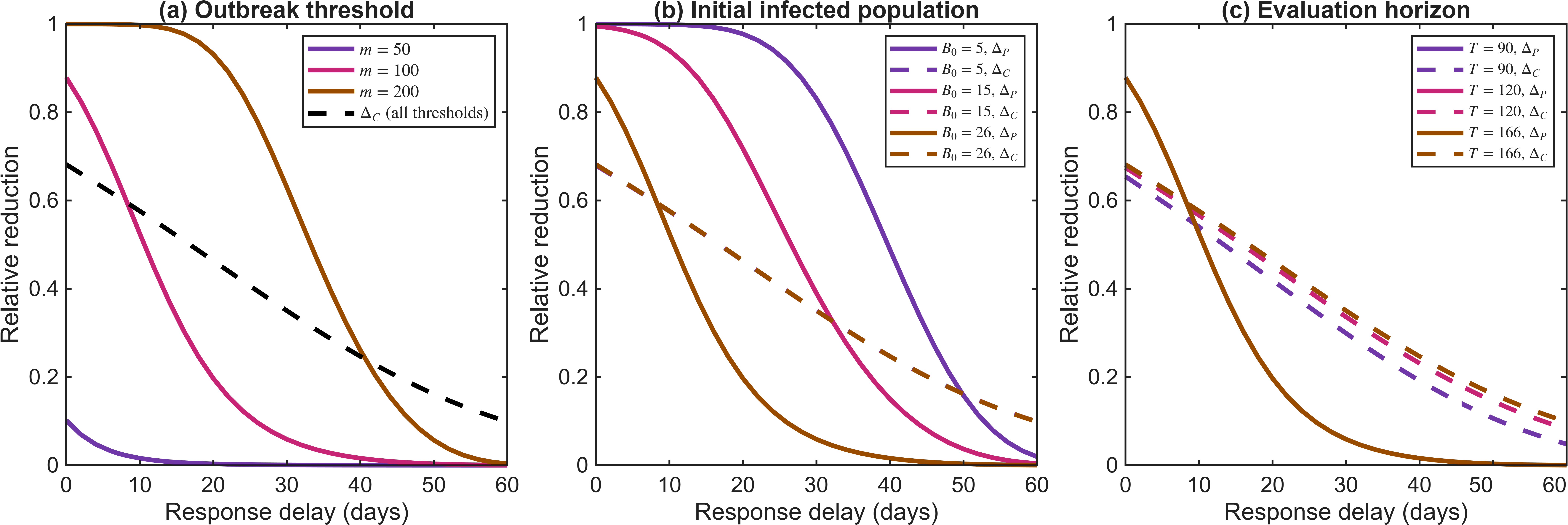}
    \caption{\textbf{Sensitivity of outbreak prevention and mitigation to outbreak threshold, initial infected population, and evaluation horizon.} Relative reductions in outbreak probability ($\Delta_P$, solid curves) and cumulative symptom onsets ($\Delta_C$, dashed curves) as functions of response delay for different values of (a) outbreak threshold $m$, (b) initial infected population $B_0=E_0+I_0$, and (c) evaluation horizon $T$. Reference values are $m=100$, $B_0=26$, and $T=166$ days, with one quantity varied at a time. In (b), the initial exposed-to-infectious ratio is preserved as closely as possible subject to integer-valued initial conditions. Throughout, $f_S=0.50$, $f_V=0$, and $d_v=14$ days.}
    \label{fig:robustness}
\end{figure}

%%%%%%%%%%%%%%%%%%%%%%%%%%%%%%%%%%%%%%%%%%%%%%%%%%%%
We examine the sensitivity of outbreak prevention and mitigation to the outbreak threshold ($m$), initial infected population ($B_0$), and evaluation horizon ($T$) by varying each quantity separately while holding the remaining model and vaccination parameters fixed. The results are shown in Fig.~\ref{fig:robustness}. Increasing the outbreak threshold substantially extends the window of opportunity for outbreak prevention, while the relative reduction in disease burden remains unchanged (Fig.~\ref{fig:robustness}(a)). Similarly, reducing the initial infected population extends the time available for outbreak prevention but has relatively little effect on the reduction in disease burden (Fig.~\ref{fig:robustness}(b)). These results indicate that vaccination may still prevent larger outbreaks even when the opportunity to prevent smaller outbreaks has largely diminished, and that the effectiveness of vaccination in outbreak prevention depends strongly on the extent of infection at the beginning of the response window. In contrast, varying the evaluation horizon has little effect on outbreak prevention and only a modest effect on disease burden reduction over the range considered (Fig.~\ref{fig:robustness}(c)). Across the scenarios considered, vaccination retains benefits in reducing disease burden at sufficiently long response delays for which its effect on outbreak probability has substantially diminished.

\setcounter{figure}{0}
\renewcommand{\thefigure}{S\arabic{figure}}

\end{document}